\documentclass[11pt,a4paper]{article}
\usepackage{amsmath,amsfonts,amssymb,mathrsfs,latexsym,bm,accents}
\usepackage{graphicx,booktabs,array}
\usepackage{xcolor}
\usepackage[UKenglish]{babel}
\usepackage[nosort]{cite}
\usepackage{chngpage}
\usepackage{tikz}

\definecolor{darkblue}{rgb}{0, 0, 0.8}
\usepackage[colorlinks=true, linkcolor=darkblue, urlcolor=darkblue,
            filecolor=darkblue, citecolor=darkblue, pdfstartview=FitH,
            pdfpagemode=UseNone, bookmarksopen=true,
            pdftitle={Four-point correlators with a double-particle operator from bubbling geometries},
            pdfauthor={David Turton, Alexander Tyukov}]{hyperref}
\usepackage[all]{hypcap}

\newcommand{\captionfonts}{\small}
\makeatletter
\long\def\@makecaption#1#2{%
  \vskip\abovecaptionskip
  \sbox\@tempboxa{{\captionfonts #1: #2}}%
 \ifdim \wd\@tempboxa >\hsize
    {\captionfonts #1: #2\par}
  \else
    \hbox to\hsize{\hfil\box\@tempboxa\hfil}%
  \fi
  \vskip\belowcaptionskip}
\g@addto@macro\bfseries{\boldmath}
\makeatother

\def\be{\begin{equation}}
\def\ee{\end{equation}}
\def\cA{{\cal A}}  \def\cB{{\cal B}}  \def\cC{{\cal C}}  \def\cD{{\cal D}}
\def\cG{{\cal G}}  \def\cH{{\cal H}}  \def\cI{{\cal I}}  \def\cJ{{\cal J}}
\def\cK{{\cal K}}  \def\cM{{\cal M}}  \def\cN{{\cal N}}  \def\cO{{\cal O}}
\def\cP{{\cal P}}  \def\cW{{\cal W}}

\newcommand{\bD}{\bar D}
\newcommand{\hD}{\widehat D}
\newcommand{\dd}{\mathrm{d}}
\newcommand{\Dt}{\Delta^{(2)}}
\newcommand{\pairO}[1]{[\cO_{#1}^{2}]}
\newcommand{\sm}{\mathsf m}
\newcommand{\htr}{h_{\rm tr}}
\newcommand{\ciso}[1]{c^{\rm #1}_{\rm iso}}
\newcommand{\yv}{\boldsymbol y}
\newcommand{\Tr}{\mathrm{Tr}}

\numberwithin{equation}{section}

\begin{document}

\vspace*{19.2mm}

\begin{center}

{\LARGE \bf{Four-point correlators with a double-particle operator \\[3mm]
from bubbling geometries}}

\vspace{12mm}

{\large \textsc{David Turton,\;\,Alexander Tyukov}}

\vspace{10mm}

\baselineskip=16pt
\parskip=3pt

Mathematical Sciences and STAG Research Centre,\\ University of Southampton,\\ Highfield,
Southampton SO17 1BJ, UK \\

\vspace{12mm}

{\upshape\ttfamily d.j.turton @ soton.ac.uk, a.tyukov @ soton.ac.uk} \\

\vspace{17mm}

\textsc{Abstract}

\end{center}

\begin{adjustwidth}{9.5mm}{10.5mm}
\vspace{3mm}
\baselineskip=14.5pt
\noindent
Holographic correlators with multi-particle operators contain valuable dynamical information about strongly coupled field theories that goes beyond the information in correlators of single-particle operators.
We compute four-point correlators in strongly coupled four-dimensional $\cN=4$ super Yang-Mills theory in which one operator is a half-BPS double particle, from light probes of Lin-Lunin-Maldacena (LLM) geometries.
We do so at cubic order in the deformation of droplets with a single mode.
The method requires neither five-point Witten diagrams nor a consistent truncation.
We consider two LLM backgrounds, whose respective droplets are an ellipse and a threefold hypotrochoid.
We obtain infinite families of supergravity correlators: two families for the ellipse, and five families for the hypotrochoid.
In the single-particle basis, one of the ellipse families and four of the hypotrochoid families have non-vanishing Mellin amplitudes.
The ellipse correlators agree precisely with a recent bootstrap result.
We also verify that the hypotrochoid correlators agree with the double-particle limit of the respective five-point amplitudes, providing a joint test of those amplitudes and our method.
In three families, the response of the ten-dimensional dilaton contains a disconnected part, in which one constituent of the double particle propagates freely to the fourth point.
It is of the same order in $1/N$ as the connected part, and in two of these families it gives the entire Mellin amplitude.
The disconnected part is the difference between the correlators with a single-trace and with a single-particle operator at the fourth point, so in de Donder-Lorentz gauge the dilaton response gives the Mellin amplitude of the correlator with the single-trace operator at that point.
\end{adjustwidth}

\thispagestyle{empty}
\newpage

\baselineskip=16pt
\parskip=3pt

{\small\setlength{\parskip}{0pt}\tableofcontents}
\newpage

\section{Introduction}
\label{sec:intro}

Holographic duality relates type IIB string theory on AdS$_5\times$S$^5$ to four-dimensional $\cN=4$ super Yang-Mills (SYM) theory with gauge group $SU(N)$~\cite{Maldacena:1997re,Gubser:1998bc,Witten:1998qj}.
In the regime of large $N$ and strong 't~Hooft coupling the dual description is type IIB supergravity, and four-point correlation functions of half-BPS operators are the simplest observables that contain dynamical information.

In this regime, four-point correlators of single-particle chiral primary operators (CPOs) were first computed using tree-level Witten diagrams~\cite{Arutyunov:2000py,Arutyunov:2002fh,Berdichevsky:2007xd,Uruchurtu:2008kp,Uruchurtu:2011wh,Arutyunov:2018neq,Arutyunov:2018tvn}.
A Mellin-space conjecture for the general correlator~\cite{Rastelli:2016nze,Rastelli:2017udc}, building on the formalism of~\cite{Mack:2009mi,Penedones:2010ue,Fitzpatrick:2011ia}, and a generating function displaying a hidden ten-dimensional conformal symmetry~\cite{Caron-Huot:2018kta} now determine all of them.
The conformal block decomposition of these correlators has been used to resolve the mixing of degenerate double-trace operators and to extract their anomalous dimensions~\cite{Alday:2017xua,Aprile:2017bgs,Aprile:2017xsp,Aprile:2018efk}.
For many purposes, at leading order in large $N$, the operators dual to the supergravity Kaluza-Klein (KK) modes can be taken to be single-trace operators.
More precisely, they are linear combinations of single-trace and multi-trace operators, known as single-particle operators~\cite{Aprile:2020uxk}; see also~\cite{Arutyunov:1999en,Arutyunov:2000ima}.
The distinction between the two plays an important role in this paper.

The next natural class of observables involves multi-particle external operators.
For unit-normalised operators, the leading connected part of a four-point function with one double-particle operator, $\langle[\cO_{r_1}\cO_{r_2}]\,\cO_s\,\cO_p\,\cO_q\rangle$, in which both constituents of the double particle interact, is of order $N^{-3}$.
Such correlators contain operator product expansion (OPE) data of triple-particle operators that are invisible in single-particle correlators, and they are sensitive at leading order to the distinction between single-trace and single-particle operators.
In vacuum perturbation theory such a correlator follows from a five-point function of single particles.
A Witten-diagram computation of the latter needs supergravity couplings up to quintic order, and the known results with non-trivial dynamics come from the bootstrap~\cite{Goncalves:2019znr,Goncalves:2023oyx,Fernandes:2025eqe}.

Correlators with one double particle were recently obtained in~\cite{Aprile:2026uxe} by a bootstrap approach that combines superconformal symmetry, the OPE and known tree-level data.
An equivalent result follows from the double-particle limit~\cite{Aprile:2026uxe} of the bootstrapped tree-level five-point amplitude of~\cite{Fernandes:2025eqe}.
This amplitude is based on a proposed AdS$\times$S factorisation formula, which builds on the earlier bootstrap results of~\cite{Goncalves:2019znr,Goncalves:2023oyx}.
Bootstrap methods have also recently been used to determine correlators with one double particle in M-theory on AdS$_7\times$S$^4$~\cite{Aprile:2026tua}.
Separately, Witten diagrams in which an external leg is a bound state, dual to a double-trace operator, were studied in~\cite{Ma:2022ihn} in a toy model of scalar fields.
At large $N$ and strong coupling, four-point functions involving dimension-four half-BPS double-trace operators have also been reconstructed from protected OPE data using the Lorentzian inversion formula~\cite{Bissi:2024tqf}.

A complementary, geometric strategy uses light probes of smooth horizonless supergravity solutions, which are dual to heavy states, to compute heavy-heavy-light-light (HHLL) correlators.
Here `heavy' and `light' refer to operators whose dimensions scale like the central charge, or remain of order one, at large central charge, respectively.
In AdS$_3$/CFT$_2$ this approach has produced several families of HHLL correlators~\cite{Galliani:2017jlg,Bombini:2017sge,Bombini:2019vnc,Giusto:2023awo} and, in a suitable limit, all-light (LLLL) correlators~\cite{Giusto:2018ovt,Giusto:2019pxc,Giusto:2020neo}; see also~\cite{Ceplak:2021wzz,Giorgi:2026utk}.
In AdS$_5$/CFT$_4$ the natural backgrounds are the half-BPS bubbling solutions of Lin, Lunin and Maldacena (LLM)~\cite{Lin:2004nb}, which are specified by black `droplets' in a two-dimensional plane.
It was shown in~\cite{Turton:2024afd} that light probes of perturbatively heavy LLM geometries yield LLLL correlators directly.
The precision holographic dictionary for these geometries was made explicit, in the single-particle basis, in~\cite{Turton:2025svk}, and the method was extended to multi-mode droplets in~\cite{Turton:2025cnn}.
Dual states of quarter-BPS AdS bubbles have been identified beyond linear order, and used to compute four-point functions with quarter-BPS operators~\cite{Ganchev:2025dzn,Giusto:2026hbo}.
In a parallel set of works, the elliptical droplet, whose ten-dimensional solution lies in a consistent truncation to five-dimensional gauged supergravity~\cite{Cvetic:2000nc,Chong:2004ce,Giusto:2024trt}, was used in~\cite{Aprile:2024lwy,Aprile:2025hlt} to compute correlators of two BPS bound states.
There the probe equation reduces to a Heun equation, which gives correlators with two- and three-particle states of $\cO_2$ on both sides.
The truncation restricts the background to the mode $n=2$, so the double particle is $[\cO_2^2]$, and the probe used there is the lightest one.
The extension of this approach to higher KK modes of the probe was announced in~\cite{Aprile:2026uxe}.

In this paper we compute correlators with one double-particle operator from bubbling geometries, by going one order further in perturbation theory than in~\cite{Turton:2024afd,Turton:2025cnn}.
We use the two simplest single-mode droplets of the normal matrix model~\cite{Vazquez:2006id}, whose dual states are each taken to be built from one CPO through second order, which is all we need.
The first is the ellipse, with mode $n=2$, which we expand in its deformation parameter $\varepsilon$.
It has been argued to be dual to a coherent state built from powers of $\cO_2$ alone~\cite{Giusto:2024trt,Aprile:2024lwy,Aprile:2025hlt}.
The single-mode droplets with $n\ge3$ are $n$-fold hypotrochoids, and for these modes no consistent truncation is known.
We use the simplest of them, the threefold one with $n=3$, expanded in a parameter $a$, and call it simply the hypotrochoid in the rest of the paper.
For its dual state we postulate the analogous form, built from powers of $\cO_3$, through quadratic order, and our results confirm it at leading order in large $N$.
The bulk calculation extends directly to $n$-fold hypotrochoids with $n>3$.

We work in de Donder-Lorentz gauge, and probe the LLM backgrounds with a KK harmonic of the ten-dimensional dilaton/axion, which obeys the minimally coupled wave equation.
The response at a definite order in the deformation, and with definite charges, is a four-point function.
It measures the matrix element of the two light operators dual to the probe between two states of the background.
At quadratic order these are two one-particle states~\cite{Turton:2024afd,Turton:2025cnn}.
At cubic order, and in the appropriate charge sector, they are the two-particle state created by $[\cO_n^2]$ and the one-particle state created by $\cO_n$, which gives the correlator
\be
\label{eq:intro-corr}
\big\langle[\cO_n^2](x_1)\,\cO_n(x_2)\,\cO_p(x_3)\,T_q(x_4)\big\rangle\,,
\ee
where $[\cO_n^2]$ is the unit-normalised double particle of the mode $n$ of the droplet, $\cO_n$ and $\cO_p$ are single-particle operators, and $T_q$ is the single-trace operator of weight $q$.

\begin{figure}[t]
\centering
\begin{tikzpicture}[scale=1.3,line width=0.8pt]
  \begin{scope}
    \draw[gray,line width=0.5pt] (0,0) circle (1);
    \draw (141:1) -- (0,0); \draw (129:1) -- (0,0);
    \draw (225:1) -- (0,0); \draw (315:1) -- (0,0); \draw (45:1) -- (0,0);
    \filldraw[fill=black!18] (0,0) circle (0.32);
    \foreach \a in {141,129,225,315,45} \fill (\a:1) circle (0.04);
    \node[anchor=south east] at (135:1.0) {$[\cO_n^2](x_1)$}; \node[anchor=north east] at (225:1.0) {$\cO_n(x_2)$};
    \node[anchor=north west] at (315:1.0) {$\cO_p(x_3)$}; \node[anchor=south west] at (45:1.0) {$\cO_q(x_4)$};
    \node at (0,-1.55) {connected part};
  \end{scope}
  \begin{scope}[xshift=5.6cm]
    \draw[gray,line width=0.5pt] (0,0) circle (1);
    \foreach \a in {135,45,225,315} \draw (\a:1) -- (0,0);
    \draw (122:1) .. controls (108:0.76) and (72:0.76) .. (58:1);
    \filldraw[fill=black!18] (0,0) circle (0.32);
    \foreach \a in {135,122,45,58,225,315} \fill (\a:1) circle (0.04);
    \node[anchor=south east] at (135:1.0) {$[\cO_n^2](x_1)$}; \node[anchor=north east] at (225:1.0) {$\cO_n(x_2)$};
    \node[anchor=north west] at (315:1.0) {$\cO_p(x_3)$}; \node[anchor=south west] at (45:1.0) {$T_nT_{q-n}(x_4)$};
    \node at (0,-1.55) {disconnected part};
  \end{scope}
\end{tikzpicture}
\caption{The two parts of the correlator~\eqref{eq:intro-corr}.
In the connected part both constituents of the double particle interact with the other operators; the grey disc stands for the interaction.
In the disconnected part one constituent propagates freely to $x_4$, where it contracts with the $T_n$ in the double-trace term $T_nT_{q-n}$ of $T_q$, while the other constituent, $\cO_n$, $\cO_p$ and $T_{q-n}$ form a connected four-point function.}
\label{fig:condis}
\end{figure}
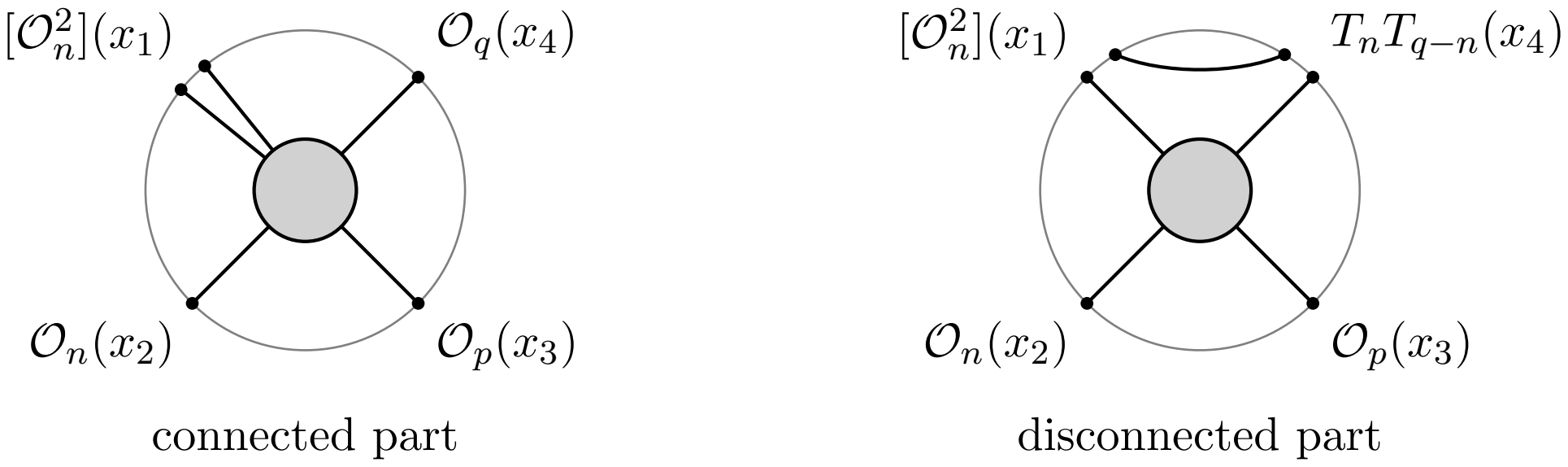

We argue that~\eqref{eq:intro-corr} is what our supergravity method computes when the probe is the ten-dimensional dilaton: the operator at $x_4$ is the single-trace operator $T_q$, and not the single-particle operator $\cO_q$.
At leading order in $1/N$, the difference between the single-trace and the single-particle operator is given by double-trace terms, and the relevant one here is $T_nT_{q-n}$.
The correlator~\eqref{eq:intro-corr} is therefore a sum of two parts, both of order $N^{-3}$.
The connected part is the correlator $\langle[\cO_n^2]\,\cO_n\,\cO_p\,\cO_q\rangle$ with the single-particle operator at $x_4$, in which both constituents of $[\cO_n^2]$ interact with the other operators.
The `disconnected part' comes from the double-trace term: one constituent of $[\cO_n^2]$ contracts with the $T_n$ in this term, while the other constituent, $\cO_n$, $\cO_p$ and $T_{q-n}$ form a connected four-point function.
The two parts are shown in Figure~\ref{fig:condis}.
In this work we consider only the dynamical part of each correlator, which gives its Mellin amplitude, and drop the terms that are pure powers of the cross-ratios, such as products of lower-point functions.
We denote the dynamical part of~\eqref{eq:intro-corr} by $\cC$, and write $\cC=\cC^{\rm con}+\frac{\mathsf a_q}{N}\,\cC^{\rm dis}$ for the sum of its connected and disconnected parts, where the coefficient $\mathsf a_q/N$ comes from the double-trace term.
The Mellin amplitude of the disconnected part is non-zero in three of the families that we study.
In the others it is zero, so the correlators with $T_q$ and with $\cO_q$ have the same Mellin amplitude.

At $x_3$, by contrast, the operator is the single-particle operator $\cO_p$ and not $T_p$.
This is because in de Donder-Lorentz gauge the probe acquires a further source at $x_3$ at first order, which supplies exactly the double-trace term by which $\cO_p$ differs from $T_p$, as we explain in Section~\ref{sec:first}.
More precisely, the probe is dual to the dilaton descendants of these operators, schematically $Q^4\cO_p$ and $Q^4T_q$, and a superconformal Ward identity relates the response to~\eqref{eq:intro-corr}.

In each of the infinite families below, we compute the particular R-symmetry component of the correlator that is selected by the charges of the bulk probe.
For the ellipse we obtain two infinite families, $\langle[\cO_2^2]\,\cO_2\,\cO_p\,T_p\rangle$ for $p\ge3$ and $\langle[\cO_2^2]\,\cO_2\,\cO_p\,T_{p+2}\rangle$ for $p\ge2$, by using the KK harmonics of the dilaton as probes.
Through the Ward identity the Mellin amplitude of the first agrees precisely, as a rational function, with the bootstrap result of~\cite{Aprile:2026uxe} for the connected part, including the absolute normalisation, which follows from the holographic dictionary.
We derive it for general $p$ directly from the ten-dimensional supergravity field equations; an independent derivation was announced in~\cite{Aprile:2026uxe}.
In the second family only the disconnected part has a non-zero Mellin amplitude.

For the hypotrochoid we obtain five infinite families $\langle[\cO_3^2]\,\cO_3\,\cO_p\,T_q\rangle$, with $q=p-3,\,p-1,\,p+1,\,p+3,\,p+5$, in compact closed form for general $p$, from $p=5$ for $q=p-3$, $p=4$ for $q=p-1$ and $p=3$ for the other three.
Every such correlator with $p,q\ge3$ and a non-zero Mellin amplitude belongs to one of these five families.
The connected parts of those with $q\le p+3$ are contained in the double-particle limit~\cite{Aprile:2026uxe} of the five-point amplitude of~\cite{Fernandes:2025eqe}, but to our knowledge none of these five families has been computed explicitly before.

We compare the five hypotrochoid families with the double-particle limit of the five-point amplitude of single-particle operators, which gives the connected part.
For the ellipse this limit was taken in~\cite{Aprile:2026uxe}; for the hypotrochoid we take it here, by the same procedure.
Each comparison is an identity between rational functions of two Mellin variables, with no free constant.
In four of the families the connected part has a non-zero Mellin amplitude, and the two results agree exactly, including the absolute normalisation.
This holds for every $p$ in the ranges above (Section~\ref{sec:CFTchecks}).
In the fifth family, $q=p+5$, the Mellin amplitude of the connected part vanishes for all $p\ge3$, both in the bulk and in the five-point limit.

These comparisons test the full Mellin amplitudes, including their poles and residues.
They thus test together the bulk method, the five-point amplitude, and the projected Ward identities, which we parametrise by powers of the cross-ratios rather than derive.
The absolute normalisation depends on the hypotrochoid state at second order in $a$, so its agreement confirms the coefficient of $[\cO_3^2]$ in this state.
The family $q=p+5$ also excludes an admixture of the single-particle operator $\cO_6$, whatever the normalisation (Section~\ref{sec:k9}).

The disconnected part distinguishes $T_q$ from $\cO_q$ in three infinite families.
We first meet it in the ellipse correlator $\langle[\cO_2^2]\,\cO_2\,\cO_2\,T_4\rangle$.
There the connected part is zero, as expected from the near-extremality of the corresponding five-point function of single particles, and the response is entirely the disconnected part, proportional to $\langle\cO_2\cO_2\cO_2\cO_2\rangle$.
The disconnected part also appears in the family $\langle[\cO_2^2]\,\cO_2\,\cO_p\,T_{p+2}\rangle$ with $p\ge3$ and in the hypotrochoid families $\langle[\cO_3^2]\,\cO_3\,\cO_p\,T_{p+3}\rangle$ and $\langle[\cO_3^2]\,\cO_3\,\cO_p\,T_{p+5}\rangle$, where it is proportional to $\langle\cO_2\cO_2\cO_p\cO_p\rangle$, $\langle\cO_3\cO_3\cO_p\cO_p\rangle$ and $\langle\cO_3\cO_3\cO_p\cO_{p+2}\rangle$ respectively.
Of these three infinite families, only $q=p+3$ also has a non-zero connected part.
In each case the coefficient of the disconnected part is the one that follows from the double-trace term in $T_q$, with no free constant.
In the family $q=p+3$ this coefficient is also tested by its ratio to the connected part, which does not depend on the normalisation of the state.

For four-point functions of single-particle operators, the multi-trace admixtures of the dual operators affect only the free connected part of the correlator, and not its dynamical part~\cite{Rastelli:2017udc}; see also~\cite{Uruchurtu:2008kp,Uruchurtu:2011wh}.
Our results show that this changes when one operator is a double particle: at order $N^{-3}$, the choice between a single-trace and a single-particle operator at the third or fourth point can change the Mellin amplitude itself.
The correlators computed in this paper are summarised in Table~\ref{tab:summary}.

\begin{table}[t]
\centering\small
\renewcommand{\arraystretch}{1.25}
\begin{tabular}{@{}l>{\raggedright\arraybackslash}p{2.05cm}>{\raggedright\arraybackslash}p{4.6cm}>{\raggedright\arraybackslash}p{5.3cm}@{}}
\toprule
Correlator & Background & Supergravity result & Independent CFT check\\\midrule
$[2^2]\,2\,p\,p$ & ellipse & $\cC^{\rm con}$, all~$p\ge3$ & bootstrap and five-point limit, all~$p\ge3$\\
$[2^2]\,2\,p\,(p+2)$ & ellipse & $\frac{\mathsf a_q}{N}\,\cC^{\rm dis}$, with $\cC^{\rm dis}=\langle22\rangle\langle22pp\rangle$ and $\cC^{\rm con}=0$, all~$p\ge2$ & $\cC^{\rm con}=0$~\cite[Section~3.2]{Aprile:2026uxe} and $\frac{\mathsf a_q}{N}\,\cC^{\rm dis}$ from the double-trace term, all~$p\ge2$\\
$[3^2]\,3\,p\,(p-3)$ & hypotrochoid & $\cC^{\rm con}$, all~$p\ge5$ & five-point limit, all~$p\ge5$\\
$[3^2]\,3\,p\,(p-1)$ & hypotrochoid & $\cC^{\rm con}$, all~$p\ge4$ & five-point limit, all~$p\ge4$\\
$[3^2]\,3\,p\,(p+1)$ & hypotrochoid & $\cC^{\rm con}$, all~$p\ge3$ & five-point limit, all~$p\ge3$\\
$[3^2]\,3\,p\,(p+3)$ & hypotrochoid & $\cC^{\rm con}+\frac{\mathsf a_q}{N}\,\cC^{\rm dis}$, with $\cC^{\rm dis}=\langle33\rangle\langle33pp\rangle$, all~$p\ge3$ & $\cC^{\rm con}$ from the five-point limit and $\frac{\mathsf a_q}{N}\,\cC^{\rm dis}$ from the double-trace term, all~$p\ge3$\\
$[3^2]\,3\,p\,(p+5)$ & hypotrochoid & $\frac{\mathsf a_q}{N}\,\cC^{\rm dis}$, with $\cC^{\rm dis}=\langle33\rangle\langle33p(p+2)\rangle$ and $\cC^{\rm con}=0$, all~$p\ge3$ & $\cC^{\rm con}=0$ from the five-point limit and $\frac{\mathsf a_q}{N}\,\cC^{\rm dis}$ from the double-trace term, all~$p\ge3$\\\bottomrule
\end{tabular}
\caption{The correlators computed in this paper.
The label $[n^2]\,n\,p\,q$ gives the weights of the four operators; in all rows the supergravity result has the single-particle operator $\cO_p$ at $x_3$ and the single-trace operator $T_q$ at $x_4$.
$\cC^{\rm con}$ is the dynamical part of the correlator with $\cO_q$ at $x_4$, that is, of the connected part, and $\cC^{\rm dis}$ is that of the disconnected part without its coefficient $\mathsf a_q/N$.
$\langle22\rangle$ and $\langle33\rangle$ denote the two-point functions between $x_1$ and $x_4$, and $\langle22pp\rangle$, for example, the four-point function $\langle\cO_2\cO_2\cO_p\cO_p\rangle$.
All results are known in closed form for general $p$, and all comparisons include the absolute normalisation.
All entries are identities between Mellin amplitudes.
All comparisons use the projected Ward identities of Section~\ref{sec:WI}, which we parametrise and test rather than derive.}
\label{tab:summary}
\end{table}

The new technical step at cubic order is a source in which the first-order wave operator acts on the second-order solution for the dilaton.
That solution contains a bulk-to-bulk propagator.
We integrate by parts on AdS$_5$ to move the derivatives of the first-order wave operator onto explicit kernels, and then use the integrated vertex of~\cite{DHoker:1999mqo} to reduce the cubic response to a finite sum of $D$-functions.
The result can be pictured as an effective Witten diagram with two internal vertices.
However, its vertices come from expanding a single wave operator on the nonlinear background, so that no cubic, quartic or quintic couplings need to be derived.

At an `extremal' internal vertex, the dimension of the outgoing field equals the sum of the dimensions of the two fields that meet there.
At such a vertex the exchange integral diverges, but the combination of the three vertex couplings that multiplies the divergence vanishes.
We treat this by analytic continuation in the dimension of the outgoing field (Section~\ref{sec:ext}).
This leaves a finite coefficient for a term in which the inner vertex is joined to the boundary point $x_4$ by a single propagator, which we call the `isolated propagator'.
The same continuation was used in~\cite{DHoker:1999jke,DHoker:2000xhf}.

In the three families with a disconnected part, one constituent of the double particle propagates freely to the fourth point through an extremal vertex, while the other constituent, $\cO_n$, $\cO_p$ and $T_{q-n}$ form a connected four-point function.
This is the analogue, for four-point functions with a double particle, of the enhanced contribution of double-trace admixtures to extremal three-point functions~\cite{DHoker:1999jke}.
Here, however, the correlator itself is not extremal; only an internal vertex is.

The structure of this paper is as follows.
In Section~\ref{sec:setup} we define the observable, review the LLM geometries, and describe the expansion of the metric through third order, including the gauge fixing.
In Section~\ref{sec:dilaton} we solve the dilaton equation order by order, and in Section~\ref{sec:bulk} we evaluate the cubic bulk integral, treat the extremal vertex, and compare the method with consistent truncations and with Witten diagrams.
In Section~\ref{sec:WI} we collect the projected superconformal Ward identities, and in Sections~\ref{sec:ellipse} and~\ref{sec:hypo} we present the results for the ellipse and for the hypotrochoid respectively.
In Section~\ref{sec:conclusions} we discuss our results.
Normalisations and explicit formulas are collected in Appendix~\ref{app:norm}, and technical details of the extremal vertex and of the low levels are given in Appendices~\ref{app:extremal} and~\ref{app:low}.

\section{The observable and the bubbling backgrounds}
\label{sec:setup}

In this section we first define the CFT observable, and explain at which order in the deformation and with which net charge it appears.
We then review the LLM solutions, introduce the two single-mode droplets used in this work together with their dual states, and describe how the background is expanded to third order and brought into de Donder-Lorentz (DDL) gauge.

\subsection{External operators}
\label{sec:states}

Let $\cO_j(x,\yv)$ denote a half-BPS single-particle CPO of weight $j$, contracted with a null six-vector $\yv$.
With $\yv_{ij}=\yv_i\cdot\yv_j$, we write
\be
g_{ij}\,=\,\frac{\yv_{ij}}{x_{ij}^2}\,,
\ee
and normalise $\langle\cO_j(1)\cO_j(2)\rangle=g_{12}^{\,j}$.
The double particle is the normalised product
\be
[\cO_n^2]\,=\,\frac{1}{\sqrt2}\,{:}\cO_n\cO_n{:}\,,\qquad
\big\langle[\cO_n^2](1)\,[\cO_n^2](2)\big\rangle=g_{12}^{\,2n}+O(N^{-2})\,.
\ee

The CPOs $\cO_p$ are single-particle operators, that is, half-BPS operators orthogonal to all multi-trace operators~\cite{Aprile:2020uxk}; see also~\cite{Arutyunov:1999en,Arutyunov:2000ima}.
They differ from the unit-normalised single traces $T_p=\Tr Z^p/\sqrt{p N^p}$ by multi-trace admixtures suppressed by $1/N$.
For a partition of $p$ into $n$ and $p-n$, with $p\ne2n$, the planar extremal three-point function $\langle T_p\,\bar T_n\,\bar T_{p-n}\rangle=\sqrt{n(p-n)p}/N$ fixes
\be
\label{eq:sp}
\cO_p\,=\,T_p-\frac{\sqrt{n(p-n)p}}{N}\,T_nT_{p-n}+\dots\,,
\ee
where the ellipsis denotes the other partitions and higher orders in $1/N$.
In this paper $n$ is the mode of the droplet: $n=2$ for the ellipse and $n=3$ for the hypotrochoid.
For identical constituents the normalisation of the square changes the coefficient.
For example, $\cO_4=T_4-\frac2N\,\cO_2^2+\dots$, or equivalently $T_4=\cO_4+\frac{2\sqrt2}{N}[\cO_2^2]+\dots$~\cite{Aprile:2020uxk,Turton:2025svk}.

For correlators of single-trace operators these admixtures matter at leading order in extremal and near-extremal configurations, where they contribute at the same order as the connected term~\cite{DHoker:1999jke,DHoker:2000xhf,Aprile:2020uxk}.
With a double particle among the external operators they can contribute also away from such configurations, since one constituent of the double particle can contract with one member of an admixture.
For the correlators of this paper this can happen at the third or at the fourth point.
As we explain in Section~\ref{sec:first}, the operator at the third point is the single-particle operator $\cO_p$, so we need only consider the fourth point, where the single-trace operator $T_q$ appears.
There, one constituent of $[\cO_n^2]$ contracts with the $T_n$ in the term $T_nT_{q-n}$ of~\eqref{eq:sp}, and we obtain
\be
\label{eq:mixing}
\big\langle[\cO_n^2](x_1)\,\cO_n(x_2)\,\cO_p(x_3)\,T_q(x_4)\big\rangle
=\big\langle[\cO_n^2]\,\cO_n\,\cO_p\,\cO_q\big\rangle
+\frac{\mathsf a_q}{N}\,g_{14}^{\,n}\,\big\langle\cO_n\,\cO_n\,\cO_p\,\cO_{q-n}\big\rangle+\dots\,.
\ee
Here $\mathsf a_q=\sqrt2\,\sqrt{n(q-n)q}$, where the factor $\sqrt2$ counts the two constituents of $[\cO_n^2]$.
For $q=2n$ the admixture is $T_n^2$, and its coefficient in~\eqref{eq:sp} is half of the general one, as in the example above.
However, a constituent of $[\cO_n^2]$ can contract with either of the two $T_n$, which gives a factor of two, so~\eqref{eq:mixing} holds with the same coefficient.
This case arises in $\langle[\cO_2^2]\,\cO_2\,\cO_2\,T_4\rangle$, where $\mathsf a_q=4\sqrt2$, and in $\langle[\cO_3^2]\,\cO_3\,\cO_3\,T_6\rangle$, where $\mathsf a_q=6\sqrt3$.
We call the four-point function $\langle\cO_n\,\cO_n\,\cO_p\,\cO_{q-n}\rangle$ in the second term of~\eqref{eq:mixing} the lower correlator.
Its dynamical part is a tree-level function that contains the factor $\sqrt{p_1p_2p_3p_4}/N^2$, where $p_i$ are the weights of the four operators: each unit-normalised operator contributes $\sqrt{p_i}$, as in the three-point function above~\eqref{eq:sp}.
Together with the explicit factor $1/N$, this makes the second term of order $N^{-3}$, the same as the first term.
We drop all terms that are pure powers of the cross-ratios, such as the products of two-point functions in the lower correlator, and use~\eqref{eq:mixing} for the dynamical parts of the correlators at order $N^{-3}$.

We call the first term of~\eqref{eq:mixing}, in which the operator at $x_4$ is the single-particle operator $\cO_q$, the `connected part' of the correlator.
We call the second term the `disconnected part', since in it one constituent of $[\cO_n^2]$ is connected to the operator at $x_4$ only by the two-point function $g_{14}^{\,n}$, and does not take part in the interaction of the other operators.
We call its coefficient $\mathsf a_q/N$ the `mixing coefficient'.
For a correlator of operators with weights $w_i$, we call $\kappa=\frac12\big(\sum_iw_i-2\max_iw_i\big)$ the degree of extremality.
We write $\kappa_4$ for the degree of extremality of a four-point function of primaries and $\kappa$ for that of the `parent' five-point function, in which the double particle is resolved into its two constituents.
In the R-symmetry components that we compute, a two-point function $g_{14}^{\,n}$ can appear only for $q\ge p+n$, and even then the disconnected part contributes only if the lower correlator is neither extremal nor next-to-extremal, since the dynamical part of such correlators vanishes at tree level.

The bulk probes compute correlators not of the half-BPS operators themselves but of their dilaton/axion descendants, $Q^4\cO_p$ at $x_3$ and $Q^4T_q$ at $x_4$, or their conjugates.
The descendant of a primary of weight $p$ has scaling dimension $p+2$, transforms in the scalar harmonic of $S^5$ of degree $k=p-2$, which we call the level, and is an eigenstate of the bonus $U(1)$ hypercharge~\cite{Intriligator:1998ig,Intriligator:1999ff,Liu:1999kg}.
The $U(1)$ R-charge within a given $SO(6)$ representation is specified separately.

\subsection{The cubic observable}
\label{sec:observable}

We now explain at which order in the deformation, and with which net charge, the correlator~\eqref{eq:intro-corr} appears.
To see how a definite matrix element is selected, consider a coherent state of the mode-$n$ particle, of the kind associated with deformed LLM droplets in~\cite{Skenderis:2007yb,Turton:2025svk}, with a bookkeeping parameter $\zeta$.
At leading planar order it reads
\be
\label{eq:coherent}
|\zeta\rangle=e^{-|\zeta|^2/2}\Big(|0\rangle+\zeta\,|n\rangle+\tfrac1{\sqrt2}\,\zeta^2\,|[n^2]\rangle+\dots\Big)\,.
\ee
Here $|n\rangle=\cO_n|0\rangle$ and $|[n^2]\rangle=[\cO_n^2]|0\rangle$, and the prefactor normalises the state, $\langle\zeta|\zeta\rangle=1$.
For an operator $A$ built from the two light insertions, the expectation value in this state contains the term
\be
\label{eq:zeta3}
\langle\zeta|A|\zeta\rangle\,=\,\dots\,+\,\zeta^2\bar\zeta\,\Big(\tfrac1{\sqrt2}\,\langle n|A|[n^2]\rangle-\langle0|A|n\rangle\Big)\,+\,\dots\,.
\ee
The second term in the parentheses comes from expanding the prefactors, whose product is $e^{-|\zeta|^2}=1-|\zeta|^2+\dots$, and multiplying by the term $\zeta\,\langle0|A|n\rangle$.
At leading planar order it cancels the part of the first term in which one constituent of the double particle contracts directly with the single particle at infinity.
Both are the same three-point function, which gives only pure powers of the cross-ratios and does not contribute to the dynamical four-point function.
Under the state-operator map, the ket places the double particle at the origin and the bra places the single particle at infinity, and their charge difference selects a Fourier component of the bulk response.
At third order in the deformation, the components of net charge $n$ and $3n$ appear at the same power of the expansion parameter.
The component of net charge $n$ contains two insertions of one sign and one of the other, and therefore computes the correlator~\eqref{eq:intro-corr}.
The state is needed only through second order: its third-order part contributes only through overlaps with the vacuum, such as $\langle0|A|n\rangle$, which give only pure powers of the cross-ratios.

\subsection{LLM geometries}
\label{sec:LLM}

Half-BPS solutions of type IIB supergravity with $SO(4)\times SO(4)\times\mathbb R$ symmetry and only the metric and five-form excited were found by Lin, Lunin and Maldacena~\cite{Lin:2004nb}.
The metric is
\be
\label{eq:LLM}
\begin{aligned}
\dd s^2&=-h^{-2}(\dd t+V_i\dd x^i)^2+h^2(\dd y^2+\dd x^i\dd x^i)+y\,e^G\dd\Omega_3^2+y\,e^{-G}\dd\widetilde\Omega_3^2\,,\\
h^{-2}&=2y\cosh G\,,\qquad z=\tfrac12\tanh G\,,\qquad
y\partial_yV_i=\epsilon_{ij}\partial_jz\,,\qquad y(\partial_iV_j-\partial_jV_i)=\epsilon_{ij}\partial_yz\,,
\end{aligned}
\ee
where $i,j=1,2$ label the LLM plane $\mathbf x=(x_1,x_2)$ and $y\ge0$.
The five-form is determined by the same data, and its overall normalisation plays no role in this paper.
The dilaton is constant, so its fluctuation obeys the minimally coupled wave equation on the background~\eqref{eq:LLM}.
The solution is determined by the boundary value of $z$ at $y=0$, which must equal $\pm\frac12$ for one of the two three-spheres to shrink smoothly.
We use the orientation in which $z=+\tfrac12$ on a compact ``droplet'' $\mathscr D$ (where $\widetilde S^3$ shrinks) and $z=-\tfrac12$ outside it.
Then
\be
\label{eq:LLMpoisson}
z(\mathbf x,y)=-\frac12+\frac{y^2}{\pi}\int_{\mathscr D}\frac{\dd^2x'}{(|\mathbf x-\mathbf x'|^2+y^2)^2}\,,\qquad
V_i(\mathbf x,y)=\frac{\epsilon_{ij}}{\pi}\int_{\mathscr D}\frac{(x_j-x'_j)\,\dd^2x'}{(|\mathbf x-\mathbf x'|^2+y^2)^2}\,.
\ee
The area of $\mathscr D$ is fixed by the quantised five-form flux, and we set it to $\pi$.
In the dual CFT, half-BPS states are described by free fermions~\cite{Corley:2001zk,Berenstein:2004kk}, and the droplet is their distribution in phase space~\cite{Lin:2004nb,Mandal:2005wv,Maoz:2005nk,Dhar:2005su}.

For the unit disk one recovers global AdS$_5\times$S$^5$ with unit radii~\cite{Lin:2004nb}; for the explicit functions $z^{(0)}$ and $V^{(0)}$, see e.g.~\cite{Turton:2025cnn}.
In terms of polar coordinates $(r,\tilde\phi)$ on the plane, the coordinate change $y=R\cos\theta$, $r=\sqrt{1+R^2}\,\sin\theta$, $\tilde\phi=\phi-t$ brings the metric to the form
\be
\label{eq:metric0}
\dd s^2=-(1+R^2)\,\dd t^2+\frac{\dd R^2}{1+R^2}+R^2\dd\widetilde\Omega_3^2+\dd\theta^2+\sin^2\theta\,\dd\phi^2+\cos^2\theta\,\dd\Omega_3^2\,.
\ee
The combination $\tilde\phi=\phi-t$ shows that a deformation of the droplet with angular dependence $e^{in\tilde\phi}$ rotates in time, and carries R-charge $n$ and energy $n$.

\subsection{Single-mode droplets and their dual states}
\label{sec:droplets}

To prepare the states that enter~\eqref{eq:intro-corr}, we need droplets whose deformation involves a single holomorphic moment.
These are provided by the normal matrix model, whose eigenvalue droplets are the LLM droplets of the corresponding states~\cite{Vazquez:2006id,Takayama:2005yq}.
Let $w=e^{i\psi}$ parametrise the unit circle and $Z=x_1+ix_2$.
A single moment $t_n$ produces a droplet whose boundary is the image of the circle under a rational map~\cite{Wiegmann:1999fr,Teodorescu:2004qm}.
We use the two simplest cases (see~\cite[eqs.~(21), (26)-(27)]{Vazquez:2006id}).

\begin{figure}[t]
\centering
\begin{tikzpicture}[scale=1.55]
  \draw[dashed,gray] (0,0) circle (1);
  \fill[black!80,opacity=0.85] plot[domain=0:360,samples=200,smooth] ({(cos(\x)+0.3*cos(\x))/sqrt(1-0.09)},{(sin(\x)-0.3*sin(\x))/sqrt(1-0.09)});
  \node at (0,-1.55) {ellipse, $n=2$};
  \begin{scope}[xshift=3.6cm]
  \draw[dashed,gray] (0,0) circle (1);
  \fill[black!80,opacity=0.85] plot[domain=0:360,samples=300,smooth] ({1.144*cos(\x)+0.392*cos(-2*\x)},{1.144*sin(\x)+0.392*sin(-2*\x)});
  \node at (0,-1.55) {hypotrochoid, $n=3$};
  \end{scope}
\end{tikzpicture}
\caption{The elliptical and hypotrochoidal droplets at equal area, drawn for $\varepsilon=a=0.3$.
The dashed curves show the undeformed unit circle.
Each computation varies only the single moment of its own droplet.}
\label{fig:droplets}
\end{figure}
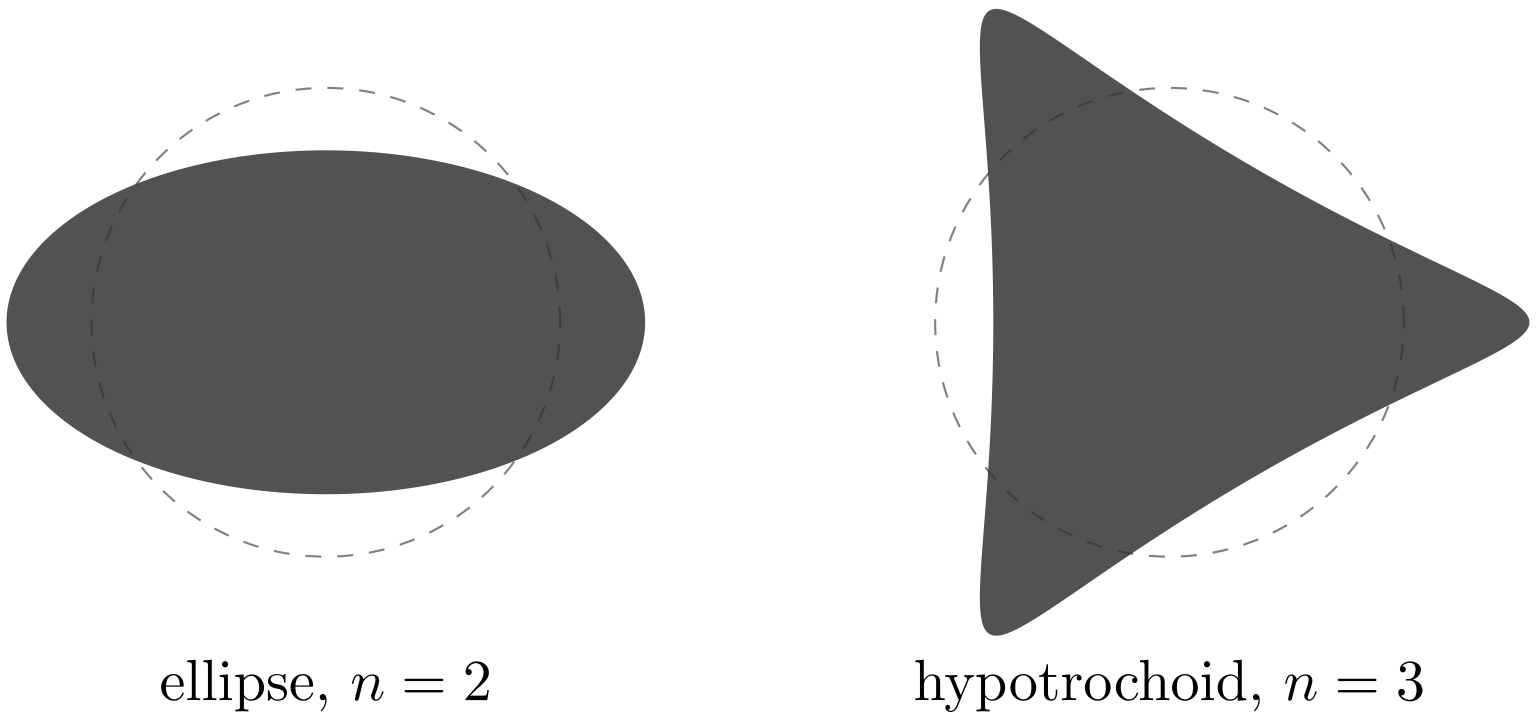

The ellipse ($n=2$) is given by
\be
\label{eq:ellipse}
Z_2(w)=\frac{w+\varepsilon\,w^{-1}}{\sqrt{1-\varepsilon^2}}
=w+\varepsilon\,w^{-1}+\tfrac12\varepsilon^2w+\tfrac12\varepsilon^3w^{-1}+O(\varepsilon^4)\,,\qquad \varepsilon=2t_2\,.
\ee
The hypotrochoid ($n=3$) is given by
\be
\label{eq:hypotrochoid}
Z_3(w)=r\,w+a\,r^2\,w^{-2}\,,\qquad r^2-2a^2r^4=1\,,
\ee
\be
Z_3(w)=w+a\,w^{-2}+a^2\,w+2a^3\,w^{-2}+O(a^4)\,,\qquad a=3t_3\,,
\ee
where we take the branch with $r\to1$ as $a\to0$.
Both curves enclose area $\pi$ exactly.
Their higher-order terms are fixed by the single moment together with the area constraint.
Prescribing only the linear displacement and choosing the second-order shape arbitrarily would prepare a different state.
In polar coordinates at fixed physical angle $\tilde\phi$, the boundaries are
\be
\label{eq:polar}
\begin{aligned}
r_2(\tilde\phi)&=1+\varepsilon\cos2\tilde\phi+\tfrac14\varepsilon^2(3\cos4\tilde\phi-1)+\tfrac18\varepsilon^3(5\cos6\tilde\phi-\cos2\tilde\phi)+O(\varepsilon^4)\,,\\
r_3(\tilde\phi)&=1+a\cos3\tilde\phi+\tfrac14a^2(5\cos6\tilde\phi-1)+2a^3\cos9\tilde\phi+O(a^4)\,.
\end{aligned}
\ee
For the ellipse this is the expansion of the exact polar radius $[(1-\varepsilon^2)/(1-2\varepsilon\cos2\tilde\phi+\varepsilon^2)]^{1/2}$.
In both cases the angular average of $r^2$ equals one through the order shown, as required by flux conservation.
The two droplets are shown in Figure~\ref{fig:droplets}.

The choice of droplet is important at the order studied here.
In the normal-matrix description the only holomorphic source has degree $n$.
Its square therefore prepares the product of two weight-$n$ particles, and the coefficient of the quadratic excitation contains the factorial from expanding the exponential of the source~\cite{Vazquez:2006id,Turton:2025svk}.
The ripple profile used in~\cite{Turton:2024afd,Turton:2025cnn} agrees with the ellipse at linear order when $n=2$.
At second order, however, it contains an admixture of the single-particle state $\cO_4$~\cite{Turton:2025svk}, which is absent for the ellipse.

We write $\lambda$ for the expansion parameter in formulas common to both droplets, so $\lambda=\varepsilon$ for the ellipse and $\lambda=a$ for the hypotrochoid.
By~\eqref{eq:polar}, the linear radial displacement is $\lambda\cos n\tilde\phi$, and all fields are expanded in $\lambda$.

At linear order, a droplet whose radius is $r(\tilde\phi)=1+\lambda\cos n\tilde\phi+O(\lambda^2)$ is dual to the state
\be
\label{eq:lineardict}
|H_{\delta_n}\rangle=|0\rangle+\delta_n\,\cO_n|0\rangle+\dots\,,\qquad \delta_n=\frac{N\lambda}{\sqrt n}\,,
\ee
with $\cO_n$ unit normalised~\cite{Skenderis:2007yb,Turton:2025svk}.
The energy of this state above the vacuum scales as $\lambda^2N^2$.
When $\lambda$ is small but independent of $N$, the state is perturbatively heavy, and the probe computes the leading terms of a HHLL correlator.
When $\lambda\sim1/N$, the state is light, and the same coefficients compute LLLL correlators.
At a fixed order in $\lambda$ the supergravity calculation does not distinguish the two regimes~\cite{Turton:2024afd,Ceplak:2021wzz}.
Throughout this paper we use the all-light interpretation.

The ellipse lies in a consistent truncation, and its dual state has been argued to be a coherent state of $\cO_2$ alone to all orders~\cite{Giusto:2024trt,Aprile:2024lwy,Aprile:2025hlt}.
Through second order, which is all we need, the coefficients of this state were obtained in~\cite{Turton:2025svk}.
To this order the state reads
\be
\label{eq:state2}
|H_\varepsilon\rangle\,=\,\Big(1-\frac{N^2\varepsilon^2}{4}\Big)|0\rangle+\frac{N\varepsilon}{\sqrt2}\,\cO_2|0\rangle+\frac{N^2\varepsilon^2}{2\sqrt2}\,[\cO_2^2]|0\rangle+O(\varepsilon^3)\,,
\ee
which is~\eqref{eq:coherent} through second order, with $\zeta=\delta_2=N\varepsilon/\sqrt2$.
The absolute normalisation of the ellipse correlators therefore needs no further input.

The linear dictionary~\eqref{eq:lineardict} leaves the coefficient of $[\cO_3^2]$ at order $a^2$ undetermined, and a second-order admixture of $\cO_6$ cannot be excluded a priori.
The first is fixed by large-$N$ factorisation of the one-point function of $(\cO_3)^2$, exactly as done for the ellipse in~\cite[Section~4]{Turton:2025svk}.
The same factorisation, together with the threefold symmetry of the droplet, which sets the one-point functions of $\cO_2$ and $\cO_4$ to zero, excludes at leading order in large $N$ other weight-six multi-particle components, such as $[\cO_2\cO_4]$ and $[\cO_2^3]$.
The second is our only assumption: we postulate that, through order $a^2$ and at leading order in large $N$, the dual state has no $\cO_6$ component, so that it has the coherent form~\eqref{eq:coherent} with $\zeta=\delta_3=Na/\sqrt3$:
\be
\label{eq:state3}
|H_a\rangle\,=\,\Big(1-\frac{N^2a^2}{6}\Big)|0\rangle+\frac{Na}{\sqrt3}\,\cO_3|0\rangle+\frac{N^2a^2}{3\sqrt2}\,[\cO_3^2]|0\rangle+O(a^3)\,.
\ee
This postulate is motivated by the analogy with the ellipse, and by the construction of the hypotrochoid in the normal matrix model, in which the holomorphic moment $t_3$ is the only source~\cite{Vazquez:2006id}.
Since $\Tr Z=0$ for $SU(N)$, there are no multi-trace operators of weight three, and $\cO_3$ is proportional to $\Tr Z^3$.
The exponential of this source therefore contains only powers of $\cO_3$, and no $\cO_6$, which is orthogonal to all multi-trace operators.
The coefficient of $[\cO_3^2]$ in~\eqref{eq:state3}, which sets the absolute normalisation of the mode-three comparisons below, follows from the linear dictionary and large-$N$ factorisation, and does not depend on this assumption, since $\cO_6$ is orthogonal to $[\cO_3^2]$.
Our results confirm both: the absence of $\cO_6$ in Section~\ref{sec:k9} and the coefficient of $[\cO_3^2]$ in Section~\ref{sec:CFTchecks}.

\subsection{Expansion to third order}
\label{sec:expansion}

We expand all fields in the single parameter $\lambda$,
\be
\label{eq:gexp}
g=g^{(0)}+\lambda\,g^{(1)}+\lambda^2g^{(2)}+\lambda^3g^{(3)}+O(\lambda^4)\,,
\ee
and similarly for the five-form.
The integrals~\eqref{eq:LLMpoisson} over the deformed droplet are expanded about the unit disk.
If $\rho(\tilde\phi;\lambda)=1+\lambda\rho_1+\lambda^2\rho_2+\lambda^3\rho_3+\dots$ is the radial position of the boundary at fixed polar angle, an integral over the droplet is $\int\dd\tilde\phi\int_0^{\rho}f(r',\tilde\phi)\,\dd r'$, where $r'$ is the polar radius on the plane and $f$ includes the polar Jacobian.
At third order the $r'$-integral contains the term
\be
\label{eq:shape}
\int_0^{\rho}f(r',\tilde\phi)\,\dd r'\,=\,\dots\,+\,\lambda^3\,\Big(\rho_3\,f(1,\tilde\phi)+\rho_1\rho_2\,\partial_rf(1,\tilde\phi)+\tfrac16\rho_1^3\,\partial_r^2f(1,\tilde\phi)\Big)\,+\,\dots\,.
\ee
The profiles~\eqref{eq:polar} make the angular structure of each order explicit.
At order $\lambda^j$ the fields carry Fourier charges $\pm n$ for $j=1$, $\{0,\pm2n\}$ for $j=2$, and $\{\pm n,\pm3n\}$ for $j=3$.
For the hypotrochoid there is no $\cos3\tilde\phi$ term in $\rho_3$, but a charge-three cubic metric is nevertheless present.
It comes from the second and third terms of~\eqref{eq:shape}, and from the nonlinear dependence of the metric~\eqref{eq:LLM} on $z$ and $V_i$.

The parameter $\psi$ of the conformal map and the physical angle $\tilde\phi=\arg Z_n$ already differ at first order.
One may either invert this relation before using~\eqref{eq:shape}, or integrate directly over the parametrised contour.
We have done the computation both ways as a check.
We computed the metric to order $\varepsilon^3$ for the ellipse and to order $a^3$ for the hypotrochoid.
The third-order metric is lengthy and not particularly illuminating, so we shall not write it explicitly.
It enters the cubic response only linearly.

\subsection{De Donder-Lorentz gauge}
\label{sec:gauge}

The metric obtained in this way must still be brought into a gauge adapted to the KK reduction.
The LLM coordinates are adapted to the droplet, not to the KK decomposition on the round sphere that defines the dual operators.
In these coordinates, even the linear perturbation contains negative powers of $\Sigma\equiv R^2+\cos^2\theta$, spread over several metric components.
The function $\Sigma$ vanishes only at $R=0$, $\theta=\pi/2$, which is the boundary of the undeformed droplet.
Expanding such a field in $S^5$ harmonics would produce infinite sums with no finite KK truncation.
The quadratic and cubic perturbations contain higher negative powers of $\Sigma$.

The standard way to resolve this is to bring the metric perturbation at each order into the gauge used in the KK analysis of~\cite{Kim:1985ez}, the de Donder-Lorentz gauge.
With $h_{MN}=\delta g_{MN}$, where $\mu,\nu$ are AdS$_5$ indices and $a,b$ are $S^5$ indices, the conditions are
\be
\label{eq:DDL}
D^a h_{(ab)}=0\,,\qquad D^a h_{a\mu}=0\,,\qquad h_{(ab)}\equiv h_{ab}-\tfrac15\,g_{ab}\,h^c{}_c\,,
\ee
where $D_a$ is the covariant derivative on the round $S^5$.
These conditions remove the longitudinal parts of the traceless sphere tensor and of the mixed vector, while trace scalar harmonics are retained.
In this gauge each field is expanded in harmonics with AdS$_5$ coefficients, and the KK masses and dual operators can be read off~\cite{Kim:1985ez,Skenderis:2006uy}.
For the perturbations constructed below, the expansion is finite at each order.

Consider first the linear order.
At this order the deformation is a supergraviton, one of the fluctuations classified in~\cite{Kim:1985ez}, as shown in~\cite{Grant:2005qc}.
A linearised diffeomorphism brings it to DDL gauge~\cite{Grant:2005qc,Turton:2024afd}.
The result is given in~\cite{Turton:2025cnn}, up to different conventions for the functions $s_l$ below.
At first order in $\lambda$ it reads
\be
\label{eq:g1}
h_{\mu\nu}=\sum_{l=\pm n}Y_l\Big[-\tfrac65\,n\,s_l\,g_{\mu\nu}+\tfrac{4}{n+1}\nabla_{(\mu}\nabla_{\nu)}s_l\Big]\,,\qquad
h_{ab}=2n\sum_{l=\pm n}s_lY_l\,g_{ab}\,,\qquad h_{\mu a}=0\,,
\ee
where $\nabla_{(\mu}\nabla_{\nu)}\equiv\nabla_\mu\nabla_\nu-\tfrac15g_{\mu\nu}\Box_A$ is the traceless Hessian on AdS$_5$, $\Box_A$ and $\Box_S$ are the Laplacians on AdS$_5$ and $S^5$, and
\be
\label{eq:slYl}
s_l=\frac{|l|+1}{4|l|}\,\frac{e^{-ilt}}{(1+R^2)^{|l|/2}}\,,\qquad Y_l=e^{il\phi}\sin^{|l|}\theta\,.
\ee
These satisfy $\Box_A s_l=|l|(|l|-4)s_l$ and $\Box_SY_l=-|l|(|l|+4)Y_l$.
With $\tilde\phi=\phi-t$, the product $s_lY_l\propto e^{il\tilde\phi}$ rotates with the droplet.

At higher orders we follow the procedure of~\cite{Turton:2024afd,Turton:2025cnn}.
At each order $j$ we first apply the lower-order diffeomorphisms, and then a new one, generated by a vector field $\xi_j$, which brings the metric into the gauge~\eqref{eq:DDL}.
The vector field takes up all the negative powers of $\Sigma$, so none remain in the metric, which is smooth everywhere.
We have constructed $\xi_2$ and $\xi_3$ for the two droplets~\eqref{eq:ellipse} and~\eqref{eq:hypotrochoid}, and the resulting metric through third order is a finite sum of harmonics of degree at most $3n$.
At second and third order the probe equation is solved directly on the background in this gauge.

\section{The dilaton through cubic order}
\label{sec:dilaton}

In this section we describe the probe calculation.
We first state the perturbative equations and boundary conditions, then review the first- and second-order solutions, following~\cite{Turton:2024afd,Turton:2025cnn}, and finally organise the cubic source into its three contributions.

\subsection{Perturbative equations and boundary conditions}
\label{sec:pert}

The linearised dilaton and axion fluctuations obey the same ten-dimensional minimally coupled massless wave equation on the background,
\be
\label{eq:box-full}
\Box_g\Phi\equiv\frac{1}{\sqrt{|g|}}\,\partial_M\Big(\sqrt{|g|}\,g^{MN}\partial_N\Phi\Big)\,=\,0\,,
\ee
so the calculation does not distinguish them, and in the CFT we focus on the hypercharge eigenstates $Q^4\cO$ and $\bar Q^4\bar\cO$.
Expanding the operator and the field in the deformation parameter, $\Box_g=\sum_{j\ge0}\lambda^j\,\Box^{(j)}$ and $\Phi=\sum_{j\ge0}\lambda^j\,\Phi^{(j)}$, turns the equation of motion into the hierarchy
\be
\label{eq:hierarchy}
\Box^{(0)}\Phi^{(j)}=\cJ^{(j)}\,,\qquad \cJ^{(j)}\equiv-\sum_{i=1}^{j}\Box^{(i)}\Phi^{(j-i)}\,,\qquad j=0,1,2,3\,.
\ee

To reduce the hierarchy~\eqref{eq:hierarchy} to five dimensions we expand in scalar harmonics on $S^5$.
The background has an $SO(4)\times SO(4)$ symmetry, and the incident wave below is invariant under the $SO(4)$ that acts on the three-sphere inside $S^5$, so only scalar harmonics invariant under this $SO(4)$ appear.
We label them by their degree $\ell$ and their magnetic charge $\sm$, the Fourier index in $\phi$, writing $I=(\ell,\sm)$:
\be
\label{eq:harmonics}
Y^{(\ell,\sm)}=e^{i\sm\phi}\,v^{|\sm|/2}\,{}_2F_1\big(-\tfrac{\ell-|\sm|}{2},\,\tfrac{\ell+|\sm|}{2}+2;\,|\sm|+1;\,v\big)\,,\qquad v=\sin^2\theta\,,\qquad \tfrac12(\ell-|\sm|)\in\mathbb Z_{\ge0}\,.
\ee
These harmonics are normalised so that their leading coefficient at small $\theta$ is one, which we call the bulk normalisation, and $Y_l\equiv Y^{(|l|,l)}$.
They satisfy $\Box_SY^{(\ell,\sm)}=-\ell(\ell+4)Y^{(\ell,\sm)}$.
We expand the field as $\Phi=\sum_IB_I(x)\,Y^I(y)$, where $x$ is a point of AdS$_5$ and $y$ a point of $S^5$, so that the coefficient $B_I$ is a scalar of mass $m_I^2=\ell_I(\ell_I+4)$ and dimension $\Delta_I=\ell_I+4$.
The coefficient of a harmonic is extracted with the conjugate harmonic and its norm,
\be
\label{eq:project}
\cJ_I\equiv\frac{\int_{S^5}\dd\Omega_5\,(Y^I)^*\,\cJ}{\int_{S^5}\dd\Omega_5\,|Y^I|^2}\,.
\ee
With this denominator, $\cJ_I$ is the coefficient of the bulk-normalised harmonic $Y^I$.

The incident wave is sourced at zeroth order, at the boundary point $x_3=\vec n$, with $\vec n=(0,0,0,1)\in\mathbb R^4$.
Its source is in the lowest-weight harmonic $Y_{-k}=e^{-ik\phi}\sin^k\theta$.
This is the only independent source that we turn on.
In de Donder-Lorentz gauge it induces a further source at $x_3$ at first order, as we discuss in Section~\ref{sec:first}.
We require the interior to be regular.
The source of a harmonic is the coefficient of $R^{\Delta_I-4}$ near the boundary, and here it is a delta function at $\vec x_3$.
Away from this point, the near-boundary expansion of each coefficient is therefore
\be
\label{eq:asympt}
B_I(R,\vec x)=R^{-\Delta_I}\,b_I(\vec x)+\dots\,,\qquad \vec x\neq\vec x_3\,,
\ee
where $b_I$ is the normalisable coefficient~\cite{deHaro:2000vlm,Bianchi:2001kw}.
These are the boundary conditions of~\cite{Turton:2024afd}.
The quantity we compute is the cubic coefficient $b_I^{(3)}(\vec x_4)$ of the dilaton harmonic, which we call simply the response.
We give supergravity results in the supergravity normalisation, and compare them with the CFT in unit-normalised operators; both normalisations and the conversion between them are collected in Appendix~\ref{app:norm}.
The zeroth-order solution is
\be
\label{eq:phi0}
\Phi^{(0)}=\widehat B_{k+4}(x)\,Y_{-k}(y)\,,\qquad
\widehat B_\Delta=\bigg(\frac{1}{2\big(\sqrt{1+R^2}\cos t-R\cos\beta\big)}\bigg)^{\Delta}\,,
\ee
where we use hyperspherical coordinates $\dd\widetilde\Omega_3^2=\dd\beta^2+\sin^2\beta(\dd\gamma^2+\sin^2\gamma\,\dd\delta^2)$ on the AdS three-sphere, adapted so that $\vec n$ lies at $t=\beta=0$.

The incoming harmonic $Y_{-k}$ has magnetic charge $-k$.
The component of net charge $n$ of the cubic response has magnetic charge $n-k$, so it lies in the harmonics $Y^{(\ell',\,n-k)}$, which we call the outgoing harmonics.
The projection~\eqref{eq:project} uses their complex conjugates $Y^{(\ell',\,k-n)}$, which carry charge $k-n$, and so does the CFT operator at $x_4$.
The degree $\ell'$ is not fixed by charge conservation, and different allowed degrees give different correlators, which we enumerate in Sections~\ref{sec:ellipse} and~\ref{sec:hypo}.

\subsection{First-order solution}
\label{sec:first}

The first-order equation $\Box^{(0)}\Phi^{(1)}=-\Box^{(1)}\Phi^{(0)}$ involves the linear background~\eqref{eq:g1}.
It was solved for general $n$ and $k$ in~\cite[Section~3.2 and Appendix~B]{Turton:2025cnn}, extending the $n=2$ solution of~\cite{Turton:2024afd}; we summarise the result and refer there for the derivation.
The right-hand side of the first-order equation simplifies considerably after an auxiliary linearised diffeomorphism~\cite{Giusto:2024trt,Turton:2025cnn}, which sets $g^{(1)}_{tR}=0$ at the cost of a non-zero $g^{(1)}_{\theta\phi}$.
The diffeomorphism is generated by
\be
\label{eq:xiprime}
\xi'^M\,=\,-\sum_{l=\pm n}\frac{2}{|l|+1}\Big(Y_l\nabla^Ms_l-s_l\nabla^MY_l\Big)\,,
\ee
where the $l=-n$ term is the complex conjugate of the $l=+n$ term.
We denote the first-order wave in the auxiliary gauge by $\Phi^{(1)\prime}$.
It is determined up to a solution of the homogeneous equation, which describes a wave with its own source on the boundary.
We choose not to add such a wave.
This choice determines which operator we have at $x_3$, as we explain at the end of this section.

For $k\ge n$, the solutions for our two droplets are as follows.
For the ellipse,
\be
\label{eq:phi1n2}
\Phi^{(1)\prime}\big|_{n=2}=-\frac{2k(k-1)}{k+3}\,s_1\,\widehat B_{k+3}\,Y^{(k,2-k)}\,,
\ee
and for the hypotrochoid,
\be
\label{eq:phi1n3}
\Phi^{(1)\prime}\big|_{n=3}=-\frac{8k(k-1)}{3(k+3)}\,s_2\,\widehat B_{k+3}\,Y^{(k,2-k)}\,Y_1-\frac{2k(k-1)(k-2)}{(k+3)(k+2)}\,s_1\,\widehat B_{k+2}\,Y^{(k-1,3-k)}\,.
\ee
Thus only the kernels of weights $k+3$ and $k+2$, together with their derivatives and the incident kernel, enter the mode-three quadratic source.

For $1\le k<n$ the solution is the limit in $k$ of the solutions above, and for $k=0$ it vanishes (Appendix~\ref{app:low}).

Before the first-order wave can be used as a source at higher order, we must transform back to DDL gauge.
This adds the pull-back of the zeroth-order wave,
\be
\label{eq:phi1DDL}
\Phi^{(1)}=\Phi^{(1)\prime}-\xi'^M\partial_M\Phi^{(0)}\,.
\ee
In particular, the pulled-back wave is non-zero at $k=0$, which is relevant to the ellipse correlator of Section~\ref{sec:4224}.

With our choice of $\Phi^{(1)\prime}$, the incident wave~\eqref{eq:phi0} determines all the sources at $x_3$.
At zeroth order its source is that of the ten-dimensional dilaton, for which one would expect the single-trace operator $T_p$~\cite{DHoker:1999jke}.
In DDL gauge, however, the pull-back of the incident wave in~\eqref{eq:phi1DDL} also gives the first-order wave a source at $x_3$, in the harmonic of degree $k-n$, for $k\ge n$.
This is the harmonic in which one expects the double-trace term $T_nT_{p-n}$ in~\eqref{eq:sp} to appear: with $T_n$ replaced by its expectation value in the background, it leaves $T_{p-n}$, whose descendant has degree $k-n$.
With the normalisations of Appendix~\ref{app:norm}, the coefficient of the source is also the one in~\eqref{eq:sp}.
It therefore turns the single-trace operator $T_p$ into the single-particle operator $\cO_p$, at first order in the background.\footnote{We will report further on this observation in future work.}

There is another possible choice.
We could cancel this source by adding to the first-order wave a homogeneous solution, the bulk-to-boundary propagator from $x_3$ in the harmonic of degree $k-n$, with a suitable coefficient.
The result would also be a valid solution, but the operator at $x_3$ would then be $T_p$, and the response would compute a different correlator.
For the ellipse families the two choices give the same Mellin amplitudes: the additional term is proportional to $\langle\cO_2\,\cO_2\,\cO_{p-2}\,\cO_q\rangle$, which is next-to-extremal for $q=p$ and extremal for $q=p+2$, so it has no Mellin amplitude at tree level.
The choice therefore matters only for the hypotrochoid.
There, with $T_p$ at $x_3$, the families $q=p-3$ and $q=p-1$ would contain an additional disconnected part for all $p\ge5$, with $g_{13}^{\,3}$ in place of $g_{14}^{\,3}$.
We choose not to add the homogeneous solution, and so we compute the correlators with the single-particle operator $\cO_p$ at $x_3$.
The comparison in Section~\ref{sec:CFTchecks} confirms this: both families agree with the five-point amplitude of single-particle operators, without the additional disconnected part.
We turn on no sources at second and third order either; they would contribute only pure powers of the cross-ratios, with no Mellin amplitude.

At $x_4$, by contrast, we only read off the response of the same field, in a single harmonic.
As we shall see in Sections~\ref{sec:4224}, \ref{sec:k7} and~\ref{sec:k9}, the operator there remains the single-trace operator $T_q$, just as one would expect for the ten-dimensional dilaton.
This identification of the operators concerns only the double-trace terms $T_nT_{p-n}$ and $T_nT_{q-n}$; we do not test their other multi-trace admixtures.

\subsection{Second-order solution}
\label{sec:second}

The second-order source $\cJ^{(2)}=-\Box^{(2)}\Phi^{(0)}-\Box^{(1)}\Phi^{(1)}$ is computed in ten dimensions, with the deformed wave operator differentiating the incident and first-order waves before the sphere projection is taken.
Projecting onto a harmonic gives five-dimensional equations,
\be
\label{eq:eom2}
\big(\Box_A^{(0)}-m_I^2\big)B^{(2)}_I=\cJ^{(2)}_I\,.
\ee
We define the Euclidean Green function by
\be
\label{eq:green}
\big(-\nabla_A^2+\Delta(\Delta-4)\big)G_\Delta(Z,W)=\frac{\delta^{(5)}(Z-W)}{\sqrt{|g_A(Z)|}}\,,
\ee
where $G_\Delta$ is regular in the interior and falls off as $R^{-\Delta}$ near the boundary, so the second-order wave has no source there.
The solution is then
\be
\label{eq:B2}
\Phi^{(2)}(Z,y)=\sum_IY^I(y)\,B^{(2)}_I(Z)\,,\qquad B^{(2)}_I(Z)=-\int\dd\mu(W)\,G_{\Delta_I}(Z,W)\,\cJ^{(2)}_I(W)\,,
\ee
where $\dd\mu(W)=\sqrt{|g_A(W)|}\,\dd^5W$.
For the cubic calculation both arguments of $G$ in~\eqref{eq:B2} must stay in the bulk, since the second-order wave is part of the source of the next equation, and the next differential operator acts on its dependence on $Z$.

For the four-single-particle correlators of~\cite{Turton:2024afd,Turton:2025cnn}, on the other hand, one takes $Z$ to the boundary at this stage.
Near the boundary the Green function becomes a bulk-to-boundary propagator,
\be
\label{eq:GtoK}
\lim_{z\to0}z^{-\Delta}\,G_\Delta\big((z,\vec x),W\big)=\frac{\Delta-1}{2\pi^2}\,K_\Delta(W;\vec x)\,,\qquad
K_\Delta(W;\vec x)=\bigg(\frac{w_0}{w_0^2+|\vec w-\vec x|^2}\bigg)^{\Delta}\,,
\ee
in Euclidean Poincar\'e coordinates $(z,\vec x)$ and $W=(w_0,\vec w)$, where the coefficient $(\Delta-1)/(2\pi^2)$ is $\Gamma(\Delta)/(2\pi^2\Gamma(\Delta-1))$ in the notation of~\cite{Turton:2024afd,Turton:2025cnn}.
The second-order response is then a single integral of a known source against $K_\Delta$, i.e.~a sum of contact $D$-functions.
As a consistency check, we have verified that our second-order solutions reproduce the correlators $\langle\cO_2\cO_2\cO_p\cO_p\rangle$ and $\langle\cO_3\cO_3\cO_p\cO_p\rangle$ of~\cite{Turton:2024afd,Turton:2025cnn} in this limit.

\subsection{The three cubic sources}
\label{sec:cubic}

Collecting the coefficient of $\lambda^3$ gives
\be
\label{eq:cubic}
\Box^{(0)}\Phi^{(3)}=-\underbrace{\Box^{(2)}\Phi^{(1)}}_{\text{first-order wave}}
-\underbrace{\Box^{(3)}\Phi^{(0)}}_{\text{cubic metric}}
-\underbrace{\Box^{(1)}\Phi^{(2)}}_{\text{interior second-order wave}}\,.
\ee

Consider first the two explicit sources.
The first source in~\eqref{eq:cubic}, $\Box^{(2)}\Phi^{(1)}$, pairs the second-order operator of the chosen droplet with the known first-order wave~\eqref{eq:phi1DDL}, and contains no internal Green function.
The second source, $\Box^{(3)}\Phi^{(0)}$, applies the cubic operator, which contains the third-order metric and products of the lower-order ones, to the elementary incident kernel~\eqref{eq:phi0}.
After the sphere projection, and once the cubic response is taken to the boundary, both sources reduce to integrals of explicit kernels and their derivatives over a single bulk point.
These contact integrals can be evaluated with the same technique as the correlators at second order~\cite{Turton:2024afd,Turton:2025cnn}, which we now summarise.

We first pass to the Euclidean frame.
With $t_e=it$, the coordinates $w_0=e^{t_e}/\sqrt{1+R^2}$ and $\vec w=w_0R\,\vec\Omega$, where $\vec\Omega$ is a unit vector on the AdS three-sphere, give Euclidean AdS$_5$ in Poincar\'e form, with measure $\dd\mu=\dd w_0\,\dd^4\vec w/w_0^5$.
The three kernels that appear in the sources are
\be
\label{eq:kernels}
\begin{gathered}
B^+_\Delta=\bigg(\frac{e^{t_e}}{\sqrt{1+R^2}}\bigg)^{\Delta}=K_\Delta(W;\infty)\,,\qquad
B^-_\Delta=\bigg(\frac{e^{-t_e}}{\sqrt{1+R^2}}\bigg)^{\Delta}=K_\Delta(W;0)\,,\\
\widehat B_\Delta=K_\Delta(W;\vec n)\,,
\end{gathered}
\ee
with $K_\Delta(W;\infty)\equiv w_0^\Delta$.
The kernel $B^-$ ends on the double particle at the origin, $B^+$ on the conjugate single particle at infinity, and $\widehat B$ on the incoming light operator at $\vec n=(0,0,0,1)$.
The fourth kernel comes from the outer Green function.
Since the bulk-to-boundary kernel in global coordinates is $K^{\rm Glob}_\Delta=|\vec x|^\Delta K_\Delta$, dividing the cylinder response by $|\vec x_4|^{\Delta_4}$ gives the correlator on $\mathbb R^4$ in the frame
\be
x_1=0\,,\qquad x_2=\infty\,,\qquad x_3=\vec n\,,\qquad x_4=X\,,\qquad U=(X-\vec n)^2\,,\qquad V=X^2\,,
\ee
which we use throughout.

Only terms containing one each of $B^+$, $B^-$ and $\widehat B$ contribute to the dynamical four-point function.
As in~\cite{Turton:2024afd,Turton:2025cnn}, we compute the derivatives explicitly and rewrite the sources as sums of products of these kernels, where kernels ending at the same point combine by adding weights.
Each term then becomes a contact integral of four kernels, i.e.~a $D$-function.
In the frame above we use
\be
\label{eq:Dhat}
\hD_{abcd}\equiv\lim_{|x_2|\to\infty}|x_2|^{2b}D_{abcd}
=\frac{\pi^2\,\Gamma\big(\frac{a+b+c+d}2-2\big)}{2\,\Gamma(a)\Gamma(b)\Gamma(c)\Gamma(d)}\,U^{\frac{a+b-c-d}2}\,V^{\frac{b+c-a-d}2}\,\bD_{abcd}(U,V)\,,
\ee
with $\bD$ as in~\cite{Dolan:2000ut,Turton:2024afd,Turton:2025cnn}.
Derivatives of $\bD$-functions obey~\cite{Dolan:2000ut,Arutyunov:2002fh,Gary:2009ae}
\be
\partial_U\bD_{abcd}=-\bD_{a+1,b+1,c,d}\,,\qquad\partial_V\bD_{abcd}=-\bD_{a,b+1,c+1,d}\,.
\ee

The third source in~\eqref{eq:cubic}, the nested source, is different in kind, because it involves two propagations.
Inserting~\eqref{eq:B2} and solving once more with $G_{\Delta_4}$, where $\Delta_4$ is the dimension of the outgoing harmonic, gives $\Phi^{(3)}$ at a bulk point $Z'$.
Only then do we take $Z'$ to the boundary point $x_4$, where by~\eqref{eq:GtoK} the outer Green function becomes $\frac{\Delta_4-1}{2\pi^2}K_{\Delta_4}$.
Up to this boundary leg and the outgoing sphere projection, the remaining integral is
\be
\label{eq:nested}
-\sum_I\int\dd\mu(W)\,\cJ^{(2)}_I(W)\int\dd\mu(Z)\,K_{\Delta_4}(Z;x_4)\;\Box^{(1)}_Z\Big[G_{\Delta_I}(Z,W)\,Y^I\Big]\,.
\ee
The derivatives in $\Box^{(1)}_Z$ act on a Green function, not on a bulk-to-boundary kernel.

The projection onto net charge $n$ also determines which parts of the second-order wave propagate.
The incoming charge is $-k$, and two insertions of a real mode $n$ shift it by $0$ or $\pm2n$.
To end in the outgoing harmonic of charge $n-k$, an outer background leg of charge $+n$ requires the zero-shift part of $\Phi^{(2)}$, with intermediate magnetic charge $-k$.
An outer background leg of charge $-n$ requires the $+2n$ part, with intermediate charge $2n-k$.
For the hypotrochoid these are the two inner sectors $\sm_I=-k$ and $\sm_I=6-k$.
The Green function in each has its own degree, and is retained until the outer vertex is integrated.

\section{Bulk integration and the extremal vertex}
\label{sec:bulk}

In this section we evaluate the nested integral~\eqref{eq:nested}.
We first move the derivatives of $\Box^{(1)}$ off the internal Green function by integrating by parts on AdS$_5$, which reduces the inner integral to scalar exchange integrals of a standard type.
We interpret the result as an effective Witten diagram.
We then treat the extremal case, in which the exchange integral diverges and an isolated propagator appears, whose coefficient we fix by the analytic continuation in dimension.
Finally, we compare the method with consistent truncations and with Witten-diagram computations in the vacuum.

\subsection{The partial adjoint of the first-order wave operator}
\label{sec:adjoint}

We start from the first variation of the scalar Laplacian under a change of the metric.
For a metric perturbation $h_{MN}=\delta g_{MN}$ with trace $\htr=g^{MN}h_{MN}$, it is
\be
\label{eq:deltabox}
\delta\Box f=-h^{MN}\nabla_M\nabla_Nf+C^N\nabla_Nf\,,\qquad C^N\equiv\tfrac12\nabla^N\htr-\nabla_Mh^{MN}\,.
\ee
This identity requires no gauge condition.
For the linear DDL background~\eqref{eq:g1} the mixed components vanish, $h_{\mu a}=0$, so on a product $f(x)\,Y^I(y)$ of an AdS function and a sphere harmonic, \eqref{eq:deltabox} gives
\be
\label{eq:boxsplit}
\delta\Box\big(fY^I\big)=-Y^I\,h^{\mu\nu}\nabla_\mu\nabla_\nu f+Y^I\,C^\mu\nabla_\mu f-f\,h^{ab}D_aD_bY^I+f\,C^aD_aY^I\,.
\ee

We now multiply $\delta\Box(fY^I)$ by an AdS test function $K$ and integrate over AdS$_5$ with the background measure.
Integrating by parts twice in the first term and once in the second, we obtain
\be
\label{eq:adjoint}
\int\dd\mu\;K\,\delta\Box\big(fY^I\big)=\int\dd\mu\;f\,\cA[K,Y^I]+\cB\,,
\ee
\be
\cA[K,Y^I]=-Y^I\nabla_\nu\nabla_\mu\big(Kh^{\mu\nu}\big)-Y^I\nabla_\mu\big(KC^\mu\big)-K\,h^{ab}D_aD_bY^I+K\,C^aD_aY^I\,.
\ee
All sphere derivatives act on the intermediate harmonic $Y^I$ and are not integrated by parts, so this is an adjoint with respect to the AdS integration only.
After the sphere integral, it leaves no AdS derivative on $f$.
The surface term is
\be
\label{eq:surface}
\cB=\int_{\partial}\sqrt\gamma\;Y^I\Big[-K\,\mathsf n_\mu h^{\mu\nu}\nabla_\nu f+f\,h^{\mu\nu}\mathsf n_\nu\nabla_\mu K+\tfrac12\,fK\,\mathsf n^\mu\nabla_\mu\htr\Big]\,,
\ee
with $\mathsf n_\mu$ the outward unit normal and $\gamma$ the induced metric on a surface of constant radial coordinate, in the limit in which it approaches the boundary.
When $f$ is a Green function, \eqref{eq:adjoint} holds in the sense of distributions at its source point.

We now specialise to the first-order background of a single-mode droplet.
For one Fourier mode $l=\pm n$ of this background we write $s_l=\frac{n+1}{4n}\,\tilde s_l$, where $\tilde s_l=K_n(Z;x_l)$ is a bulk-to-boundary kernel ending on the point $x_l$ at which the state is inserted, with $x_l=0$ for $l>0$ and $x_l=\infty$ for $l<0$.
The metric~\eqref{eq:g1} then reads
\be
h_{\mu\nu}=\sum_{l=\pm n}Y_l\Big[-\tfrac{3(n+1)}{10}\,g_{\mu\nu}\,\tilde s_l+\tfrac{1}{n}\nabla_{(\mu}\nabla_{\nu)}\tilde s_l\Big]\,,\qquad
h_{ab}=\sum_{l=\pm n}\tfrac{n+1}{2}\,\tilde s_l\,Y_l\,g_{ab}\,,
\ee
where $\nabla_{(\mu}\nabla_{\nu)}$ is the traceless Hessian of~\eqref{eq:g1}.
Using $R_{\mu\nu}=-4g_{\mu\nu}$, we have $\nabla^\mu\nabla_{(\mu}\nabla_{\nu)}\tilde s=\tfrac45(n-5)(n+1)\nabla_\nu\tilde s$.
Thus
\be
\htr=\sum_l(n+1)\,\tilde s_lY_l\,,\qquad C^\mu=\sum_l\tfrac{4(n+1)}{n}\,Y_l\nabla^\mu\tilde s_l\,,\qquad C^a=0\,.
\ee
The vanishing of $C^a$ is a useful check of the coefficients and of the ten-dimensional trace.
Substituting into $\cA$, and using $-D^2Y^I=\Delta_I(\Delta_I-4)Y^I$ for the intermediate harmonic of dimension $\Delta_I$, gives for each mode
\be
\label{eq:Acompact}
\begin{aligned}
\frac{\cA[K,Y^I]}{Y_lY^I}={}&-\frac{1}{n}\,\nabla_\mu\nabla_\nu K\,\nabla^\mu\nabla^\nu\tilde s_l+\frac{n-1}{2}\,\tilde s_l\,\Box_AK-\frac{(n-4)(n+1)}{n}\,\nabla K\cdot\nabla\tilde s_l\\
&+\frac{n+1}{2}\big[\Delta_I(\Delta_I-4)-n(n-4)\big]K\,\tilde s_l\,.
\end{aligned}
\ee

We now take the test function to be the outgoing kernel, $K=K_{\Delta_4}(Z;x_4)$, and define
\be
\chi_{l4}=x_{l4}^2\,K_1(Z;x_l)\,K_1(Z;x_4)\,,
\ee
where $x_{l4}^2=x_4^2$ for $x_l=0$, while for $x_l=\infty$ the factor $x_{l4}^2$ is replaced by one, since the power of $|x_l|$ is absorbed into the definition of the operator at infinity.
The contractions of the gradients and of the second derivatives are
\be
\nabla K_{\Delta_4}\cdot\nabla K_n=n\Delta_4K_nK_{\Delta_4}(1-2\chi_{l4})\,,
\ee
\be
\nabla_\mu\nabla_\nu K_{\Delta_4}\nabla^\mu\nabla^\nu K_n=n\Delta_4K_nK_{\Delta_4}\big[(n+1)(\Delta_4+1)(1-2\chi_{l4})^2+3-n-\Delta_4\big]\,.
\ee
Collecting the terms with $j=0,1,2$ powers of $\chi_{l4}$ gives
\be
\label{eq:shifted}
\cA[K_{\Delta_4},Y^I]=Y_lY^I\sum_{j=0}^{2}c_j\,P_j(Z;x_4)\,,\qquad P_j(Z;x_4)=\big(x_{l4}^2\big)^jK_{n+j}(Z;x_l)\,K_{\Delta_4+j}(Z;x_4)\,,
\ee
\be
\label{eq:cj}
\begin{gathered}
c_0=-\tfrac{n+1}{2}\,(n+\Delta_4-\Delta_I)(n+\Delta_4+\Delta_I-4)\,,\\
c_1=2(n+1)\,\Delta_4\,(2\Delta_4+n-2)\,,\qquad
c_2=-4(n+1)\,\Delta_4(\Delta_4+1)\,.
\end{gathered}
\ee

It remains to examine the surface term~\eqref{eq:surface}.
We take $f=G_{\Delta_I}(\cdot,W)$ with $W$ in the interior.
We evaluate it on the surface of constant $z$, where $z$ is the radial Poincar\'e coordinate of the integration point $Z=(z,\vec x)$, and take $z\to0$.
Near a generic boundary point, all three terms of~\eqref{eq:surface} scale as $z^{n+\Delta_I+\Delta_4-4}$.
This power is always positive.
Near the insertion points one rescales the four tangential coordinates by $z$ before integrating, after which the surface integral scales as $z^{n+\Delta_I-\Delta_4}$ near $x_4$ and, for $x_l=0$, as $z^{\Delta_I+\Delta_4-n}$ near $x_l$.
The case $x_l=\infty$ is related to $x_l=0$ by an inversion, and gives the same power in the inverted coordinates.
For distinct insertions the surface term therefore vanishes when
\be
\label{eq:triangle}
|\Delta_4-n|<\Delta_I\,.
\ee

The inequality is saturated when $\Delta_4=\Delta_I+n$.
The surface integral then scales as $z^0$ near $x_4$, so it does not vanish as $z\to0$ and can leave a finite contribution localised at $x_4$.
In the same region each of the three integrals over $Z$, with $j=0,1,2$ in~\eqref{eq:shifted}, diverges logarithmically.
This is the extremal case, which we treat in Section~\ref{sec:ext} by analytic continuation in dimension.

When~\eqref{eq:triangle} holds, the inner integral of~\eqref{eq:nested} becomes
\be
\label{eq:inner}
\int\dd\mu(Z)\,K_{\Delta_4}(Z;x_4)\,\Box^{(1)}_Z\big[G_{\Delta_I}(Z,W)\,Y^I\big]\;\longrightarrow\;\sum_{l=\pm n}Y_lY^I\sum_{j=0}^{2}c_j\int\dd\mu(Z)\,G_{\Delta_I}(Z,W)\,P_j(Z;x_4)\,,
\ee
where the arrow indicates that the sphere integral against the outgoing harmonic is still to be taken.
Each term on the right is a scalar exchange integral with two bulk-to-boundary kernels and no derivatives.

\subsection{Integrated vertices and effective Witten diagrams}
\label{sec:effective}

Integrals of the form appearing in~\eqref{eq:inner} were evaluated in~\cite[eqs.~(2.21)-(2.24)]{DHoker:1999mqo}.
The two kernels in $P_j$ end on $x_l$ and on $x_4$ and have weights $n+j$ and $\Delta_4+j$, whose difference $\Delta_4-n$ does not depend on $j$.
By the Green-function equation, the integral
\be
I_j(W;x_4)=\int\dd\mu(Z)\,G_{\Delta_I}(W,Z)\,P_j(Z;x_4)
\ee
satisfies an inhomogeneous hypergeometric equation.
When $n+\Delta_4+2j-\Delta_I$ is a positive even integer, its particular solution with the correct asymptotics is a finite sum,
\be
\label{eq:DFR}
I_j(W;x_4)=\sum_{m=m_{\min}}^{\Delta_4+j-1}a^{(j)}_m\,\big(x_{l4}^2\big)^{m-\Delta_4}\,K_{m+n-\Delta_4}(W;x_l)\,K_m(W;x_4)\,,\qquad m_{\min}=\tfrac12(\Delta_I+\Delta_4-n)\,,
\ee
where the coefficients follow from the downward recursion
\be
a^{(j)}_{\Delta_4+j-1}=\frac{1}{4(n+j-1)(\Delta_4+j-1)}\,,\qquad
a^{(j)}_{m-1}=\frac{(m-m_{\min})\big(m-2+\frac{\Delta_I+n-\Delta_4}{2}\big)}{(m-1)(m-1+n-\Delta_4)}\,a^{(j)}_m\,.
\ee
In our case $n+\Delta_4+2j-\Delta_I$ is always even, and it is never negative, since the sphere integral of the three harmonics vanishes for $\Delta_I>\Delta_4+n$.
The combination $n+\Delta_4+2j-\Delta_I$ vanishes only for $j=0$ and $\Delta_I=\Delta_4+n$, which happens for several intermediate modes.
The sum~\eqref{eq:DFR} for $I_0$ is then empty, although the integral $I_0$ itself is finite and non-zero.
However, $I_0$ is multiplied by the coupling $c_0$ in~\eqref{eq:cj}, which contains the factor $n+\Delta_4-\Delta_I$ and vanishes, so $I_0$ does not contribute to~\eqref{eq:inner}.
The structures $P_j$ differ only in the starting point of the recursion; the lower end $m_{\min}$, the ratio of successive coefficients and the weight $m+n-\Delta_4$ of the kernel at $x_l$ are the same for $j=0,1,2$.
Each term in~\eqref{eq:inner} therefore becomes a finite sum of products of two kernels at $W$, which end on $x_l$ and on $x_4$.
The remaining integral over $W$ is against the second-order source $\cJ^{(2)}_I(W)$, which we write as a sum of products of kernels ending on $0$, $\infty$ and $\vec n$, as in Section~\ref{sec:cubic}.
Each term is then again a $D$-function.
The cubic response is therefore a finite sum of $D$-functions, as for the two explicit sources.

\begin{figure}[t]
\centering
\includegraphics[width=.4\linewidth]{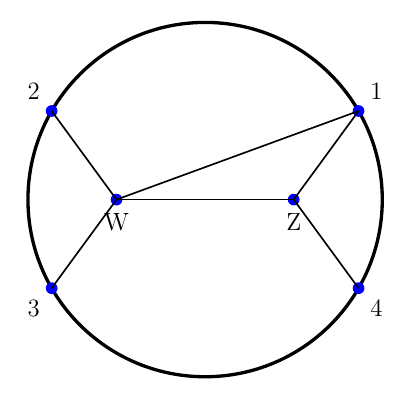}
\caption{Effective Witten diagram for the contribution $\Box^{(1)}\Phi^{(2)}$ to the cubic response.
At the inner vertex $W$ the incoming dilaton and two background legs form the quadratic source.
The internal line is the bulk-to-bulk propagator of the second-order wave.
At the outer vertex $Z$ the remaining background leg is absorbed and the outgoing dilaton propagates to $x_4$.
The two background legs ending on $x_1$ correspond to the two constituents of the double particle.
The operator $\Box^{(1)}$ at $Z$ contains the sum of the modes $s_{+n}$ and $s_{-n}$, which end on $x_1=0$ and $x_2=\infty$, so there are two diagrams. We draw only the one with $s_{+n}$ at $Z$; in the other one $s_{-n}$ is absorbed at $Z$, and both legs from $x_1$ are absorbed at $W$.}
\label{fig:witten}
\end{figure}

The steps above have a simple pictorial summary, shown in Figure~\ref{fig:witten}.
At the inner vertex $W$, the incoming dilaton from $x_3$ and two background legs form the quadratic source, and the second-order wave then propagates from $W$ to $Z$ through $G_{\Delta_I}(Z,W)$.
At the outer vertex $Z$, a third background leg is absorbed by $\Box^{(1)}$.
The outgoing field then propagates from $Z$ to the boundary point $x_4$ through $K_{\Delta_4}(Z;x_4)$.
The partial adjoint then moves the derivatives at $Z$ onto the explicit kernels, and the integrated vertex~\eqref{eq:DFR} collapses $Z$ onto $W$.

There are two such diagrams, and we draw only one of them.
Of the three background legs, two end on $x_1$, where the double particle is inserted, and one ends on $x_2$, where the conjugate single particle is inserted.
The leg absorbed at $Z$ can be of either kind, since $\Box^{(1)}$ contains the sum of the two modes $s_{+n}$ and $s_{-n}$ of~\eqref{eq:g1}, which end on $x_1=0$ and on $x_2=\infty$, respectively.
For a given intermediate harmonic $Y^I$, which of the two modes contributes is determined by the triple overlap of spherical harmonics $\int_{S^5}\dd\Omega_5\,(Y^{(\ell',\,n-k)})^*\,Y_{\pm n}\,Y^I$, which is non-zero only if the magnetic charges add up and $|\ell'-n|\le\ell_I\le\ell'+n$.
If the leg absorbed at $Z$ ends on $x_1$, as in Figure~\ref{fig:witten}, the source at $W$ contains one leg from $x_1$ and one from $x_2$, and the second-order wave has magnetic charge $-k$.
If it ends on $x_2$, the source at $W$ contains both legs from $x_1$, and the second-order wave has magnetic charge $2n-k$.

We emphasise that this is an effective diagram for the iterative solution of a single field equation, not a Witten diagram of the usual vacuum perturbation theory.
Its vertices are Taylor coefficients of the deformed wave operator on a nonlinear LLM background, rather than individually gauge-invariant cubic and quartic couplings, and there is no sum over exchanged supergravity fields.
The diagram explains the order of integrations, while the nonlinear dynamics of the heavy state is already contained in the LLM metric.

\subsection{The extremal vertex}
\label{sec:ext}

Suppose now that the outgoing dimension saturates the inequality~\eqref{eq:triangle}, which, for fixed $n$ and $\Delta_I$, is the upper end of the allowed range of $\Delta_4$,
\be
\label{eq:extremal}
\Delta_4\,=\,\Delta_I+n\,.
\ee
Then the three-leg vertex at $Z$ is extremal.
The exchange integral converges only if the difference of the weights of its two kernels is smaller than $\Delta_I$~\cite[eq.~(3.2a)]{DHoker:1998ecp}.
Here this difference is $(\Delta_4+j)-(n+j)=\Delta_I$ for all three structures $P_j$, so the three integrals diverge and the finite sum~\eqref{eq:DFR} does not apply.
The divergence comes from the region where $Z$ approaches $x_4$.
There $G_{\Delta_I}(W,Z)$ tends to a multiple of $K_{\Delta_I}(W;x_4)$, and $K_{n+j}(Z;x_l)$ to a multiple of $(x_{l4}^2)^{-n-j}$.
The factor $(x_{l4}^2)^j$ of $P_j$ then cancels the dependence on $j$, so the divergence multiplies the same function for all three structures,
\be
\label{eq:isolated}
\big(x_{l4}^2\big)^{-n}\,K_{\Delta_I}(W;x_4)\,,
\ee
which we call the `isolated propagator'.
It contains no kernel ending on $x_l$.
The divergence is logarithmic, and in the same region the surface term~\eqref{eq:surface} does not vanish.

We regularise by analytic continuation in the dimension of the outgoing field,
\be
\label{eq:etashift}
\Delta_4\;\to\;\Delta_4-\eta\,,\qquad \eta>0\,,
\ee
both in the kernel $K_{\Delta_4}$ and in the couplings~\eqref{eq:cj}, and take $\eta\to0$ at the end.
At finite $\eta$ all integrals converge, the surface term at $x_4$ scales as $z^\eta$ and vanishes, and~\eqref{eq:inner} holds.
For a family of extremal three-point functions this continuation was shown in~\cite{DHoker:1999jke} to agree with the evaluation of boundary terms at exact extremality with Dirichlet conditions at the cutoff, and it was used at an extremal vertex of a five-point function in~\cite{DHoker:2000xhf} (see also~\cite{Erdmenger:1999pz}).
We use it throughout this paper.

At finite $\eta$ the exchange integrals are known exactly~\cite[eq.~(3.11)]{DHoker:1998ecp}, and we evaluate them in Appendix~\ref{app:extremal}.
Each of the three integrals contains the isolated propagator, with a coefficient that has a simple pole in $\eta$.
In the sum over the three structures the poles cancel, and a finite coefficient remains.
Altogether we obtain
\be
\label{eq:fullboundary}
\begin{gathered}
\begin{aligned}
\lim_{\eta\to0^+}\int\dd\mu(Z)\,G_{\Delta_I}(W,Z)\sum_{j=0}^2c_j\,P_j(Z;x_4)\,={}&\frac{n+1}{2}\,P_0(W;x_4)-\Delta_4\,P_1(W;x_4)\\
&+\ciso{}\,\big(x_{l4}^2\big)^{-n}K_{\Delta_I}(W;x_4)\,,
\end{aligned}\\[6pt]
\ciso{}\,=\,\frac{(\Delta_I-1)(\Delta_I-2)}{\Delta_4-1}\,,
\end{gathered}
\ee
where $P_j(W;x_4)$ on the right is evaluated at $\eta=0$.
For the ellipse example $(n,\Delta_I,\Delta_4)=(2,4,6)$ this gives $\ciso{}=\frac65$, and for the hypotrochoid at $k=3$, with $(n,\Delta_I,\Delta_4)=(3,7,10)$, it gives $\ciso{}=\frac{10}3$.

Finally, we discuss when the isolated term contributes to the dynamical four-point function.
This is different for the two diagrams of Section~\ref{sec:effective}, in which the background leg absorbed at $Z$ ends on $x_2=\infty$ or on $x_1=0$.
If $x_l=x_2=\infty$, the factor $(x_{l4}^2)^{-n}$ in~\eqref{eq:isolated} is absorbed into the operator at infinity.
The integral over $W$ then has only three boundary points and gives a pure power of the cross-ratios, which does not contribute to the Mellin amplitude.
If $x_l=x_1=0$, the factor $(x_{l4}^2)^{-n}$ is the spacetime dependence of the two-point function $g_{14}^{\,n}$ between the double particle and $x_4$, and the integral over $W$ still involves four distinct points.
It then gives a four-point function multiplied by $g_{14}^{\,n}$, which is the bulk counterpart of the disconnected part in~\eqref{eq:mixing}.
The second case requires an intermediate harmonic of magnetic charge $-k$ and degree $\Delta_4-n-4$.
When this harmonic exists, the isolated term contributes to the Mellin amplitude if that four-point function has one, and otherwise only to pure powers of the cross-ratios.
This is a property of the internal vertex rather than of the degree of extremality of the correlator: in Section~\ref{sec:k7}, for example, the internal vertex is extremal although the parent five-point function has $\kappa=3$.

\subsection{Comparison with other methods}
\label{sec:compare}

Correlators with BPS bound states were computed from the elliptical LLM droplet in~\cite{Aprile:2024lwy,Aprile:2025hlt}.
This droplet is special, since the full ten-dimensional solution lies in the $SO(4)$-invariant consistent truncation of type IIB supergravity~\cite{Cvetic:2000nc}, where it describes the half-BPS ``AdS bubble''~\cite{Chong:2004ce,Liu:2007xj,Chen:2007du,Giusto:2024trt}.
The probe used there is the dilaton zero mode, dual to the descendant $Q^4\cO_2$ of $\cO_2$.
In this setting the probe equation separates and reduces to a Heun equation, which can be solved to high order in the deformation.
Expanding its solution to fourth and sixth order gives correlators with two- and three-particle states of $\cO_2$ on both sides, such as $\langle[\cO_2^2][\cO_2^2]\cO_2\cO_2\rangle$ and $\langle[\cO_2^3][\cO_2^3]\cO_2\cO_2\rangle$.

The limitation of this approach is that the truncation keeps only the fields dual to the multiplet of $\cO_2$.
The background therefore contains only the mode $n=2$, and the multi-particle operators are powers of $\cO_2$.
For the modes $n\ge3$ no consistent truncation is known, so operators such as $[\cO_3^2]$ are out of reach.
Our approach, by contrast, works directly in ten dimensions, with the full KK tower of the probe and with any single-mode droplet.
The first-order wave is known for all $n$~\cite{Turton:2025cnn}, and the adjoint operator, the integrated vertices and the treatment of the extremal vertex in this section hold for general $n$.
For each mode one only has to construct the metric through third order in de Donder-Lorentz gauge and project the sources onto the harmonics, as we have done for $n=2$ and $n=3$.
The bulk calculation extends directly to $n$-fold hypotrochoids with $n>3$.
Their dual states through second order must be determined separately, or postulated as for $n=3$.\footnote{Determining them with the method of~\cite{Turton:2025svk} requires extending the precision holographic dictionary to operators of dimension higher than four.}

In the vacuum Witten-diagram approach any correlator can be computed in principle, and one with a double particle would follow from a five-point function of single particles.
For four-point functions of KK modes this programme took many years~\cite{DHoker:1999kzh,Arutyunov:2000py,Uruchurtu:2008kp,Arutyunov:2018neq,Arutyunov:2018tvn}.
The known five-point functions with non-trivial dynamics~\cite{Goncalves:2019znr,Goncalves:2023oyx,Fernandes:2025eqe} were instead obtained by bootstrap methods.
In~\cite{Goncalves:2019znr}, for example, the Witten diagrams were themselves bootstrapped: the correlator was written as a sum of exchange and contact diagrams with unknown coefficients, which were fixed by factorisation and superconformal symmetry.
Witten diagrams in which one external leg is a bound state were studied in~\cite{Ma:2022ihn}, for scalar fields with generic dimensions, which is a toy model rather than the bulk dual of an actual CFT.
There the diagrams are reduced, using the same integrated vertex identity~\cite{DHoker:1999mqo}, to a basic exchange diagram, and our effective diagram of Figure~\ref{fig:witten} has this topology.
To apply this method to a real holographic theory such as $\cN=4$ SYM, however, one would need the cubic, quartic and quintic couplings of the KK modes of type IIB supergravity on AdS$_5\times$S$^5$, including couplings with derivatives, whose derivation is impractical~\cite{Goncalves:2019znr}, and one would have to sum over all the scalars, vectors and gravitons that can be exchanged in each correlator.
In our approach, by contrast, none of these couplings has to be derived and there is no sum over exchanged supergravity fields: all their effects are contained in the LLM metric, and the probe obeys a single wave equation.
We thus obtain the dynamical part of correlators of $\cN=4$ SYM for the full KK tower of the probe, and compare it with independent CFT results, including the absolute normalisation.

\section{Projected superconformal Ward identities}
\label{sec:WI}

The bulk calculation computes correlators in which the two light operators are the dilaton descendants of $\cO_p$ and $T_q$.
To compare with CFT results, which are usually stated for the half-BPS operators themselves, we need the superconformal Ward identities that relate the two.
These identities depend only on the weights and R-charges, so they are the same for $T_q$ and for $\cO_q$.

We use the standard superconformal decomposition of correlators of half-BPS operators.
For four such operators $O_{p_i}$ of weights $\vec p=(p_1,p_2,p_3,p_4)$, which can be single-particle, single-trace or double-particle operators, we write
\be
\label{eq:Hdecomp}
\big\langle O_{p_1}O_{p_2}O_{p_3}O_{p_4}\big\rangle
=\cP_{\vec p}\,\Big[\cG^{\rm free}_{\vec p}+\cI(U,V;\sigma,\tau)\,\cH_{\vec p}(U,V;\sigma,\tau)\Big]\,,
\ee
where $\cP_{\vec p}$ is a product of propagators carrying the external weights, $\cG^{\rm free}_{\vec p}$ is the free-field contribution, and $\cH_{\vec p}$ is the dynamical function.
When the double particle is at point~1 we write $\vec p=([n^2],n,p,q)$.
The cross-ratios, as in~\cite{Aprile:2026uxe}, are
\be
U=\frac{x_{12}^2x_{34}^2}{x_{13}^2x_{24}^2}\,,\qquad V=\frac{x_{14}^2x_{23}^2}{x_{13}^2x_{24}^2}\,,\qquad
\sigma=\frac{\yv_{13}\yv_{24}}{\yv_{12}\yv_{34}}\,,\qquad\tau=\frac{\yv_{14}\yv_{23}}{\yv_{12}\yv_{34}}\,,
\ee
and the factor
\be
\label{eq:I}
\cI=V+\sigma V(V-1-U)+\tau(1-U-V)+\sigma\tau\,U(U-1-V)+\sigma^2UV+\tau^2U
\ee
is required by superconformal symmetry~\cite{Eden:2000bk,Nirschl:2004pa,Rastelli:2016nze}.
The charges of the bulk probe select either $(\sigma,\tau)=(1,0)$ or $(0,1)$, where $\cI(1,0)=V^2$ and $\cI(0,1)=1$.
In the first case the polarisations at $x_2$ and $x_3$ coincide, so $\yv_{23}=0$.
In the second case those at $x_1$ and $x_3$ coincide, so $\yv_{13}=0$.
The dynamical function $\cH_{\vec p}$ is a polynomial in $\sigma$ and $\tau$~\cite[Section~2.1]{Aprile:2026uxe}, and for the correlators of this paper it is at most linear.
When it is linear, our calculation, in which $\sigma$ and $\tau$ are fixed, gives only one combination of its three coefficients.
When it does not depend on $\sigma$ and $\tau$, our calculation determines it completely.
This is the case for the ellipse, for the hypotrochoid family $q=p+5$, and for the lowest members $(p,q)=(5,2)$, $(4,3)$ and $(3,4)$ of the families $q=p-3$, $q=p-1$ and $q=p+1$.

We work in the frame of Section~\ref{sec:cubic}, in which $U=(X-\vec n)^2$ and $V=X^2$, and denote the dynamical part of a correlator in this frame by $\cC$.
The supercharges that turn the primaries at $x_3$ and $x_4$ into their dilaton descendants act together as four translations, and produce two powers of the Laplacian in $X$~\cite{Eden:2000bk,Drummond:2006by,Goncalves:2014ffa,Belitsky:2014zha,Turton:2024afd}.
On functions of $U$ and $V$ this Laplacian gives the operator~\cite[eq.~(4.15)]{Turton:2024afd}
\be
\label{eq:Dt}
\Dt\equiv\tfrac14\,\Box_X=U\partial_U^2+V\partial_V^2+(U+V-1)\partial_U\partial_V+2(\partial_U+\partial_V)\,.
\ee
For the equal-weight correlators $\langle\cO_n\bar\cO_n\bar\cO_{k+2}\cO_{k+2}\rangle$ of~\cite{Turton:2024afd,Turton:2025cnn}, the Ward identity reads $\cC^{\rm desc}=(\Dt)^2\,\cC^{\rm CPO}$, where the labels denote the correlators of the descendants and of the primaries.
For the correlators of this paper it becomes
\be
\label{eq:ward}
\cC^{\rm desc}_{k,\ell'}=\cD_m\big[\cC^{\rm CPO}_{[n^2]\,n\,p\,q}\big]\,,\qquad \cD_m[f]\equiv V^{-m}\,(\Dt)^2\big[V^{m}f\big]\,,\qquad m=\tfrac12(n+q-p)\,,
\ee
where $k=p-2$ is the degree of the incoming harmonic at $x_3$ and $\ell'=q-2$ that of the outgoing harmonic at $x_4$.
Since $\yv_{23}=0$ in the component $(1,0)$, the integer $m$ is the power of the $14$ propagator, and conjugation by $V^m$ accounts for it.
We call the differential operator $\cD_m$ the Ward-identity (WI) operator, and list it for all our correlators in Table~\ref{tab:families}.

\begin{table}[t]
\centering\small
\renewcommand{\arraystretch}{1.3}
\begin{tabular}{@{}llccccc@{}}
\toprule
Background & Correlator & Range of $p$ & $(\sigma,\tau)$ & $m$ & WI operator & $\kappa$\\\midrule
ellipse & $\langle\pairO2\,\cO_2\,\cO_p\,T_{p}\rangle$ & $p\ge3$ & $(1,0)$ & 1 & $V^{-1}(\Dt)^2V$ & 3\\
& $\langle\pairO2\,\cO_2\,\cO_p\,T_{p+2}\rangle$ & $p\ge3$ & $(1,0)$ & 2 & $V^{-2}(\Dt)^2V^2$ & 2\\
& $\langle\pairO2\,\cO_2\,\cO_2\,T_{4}\rangle$ & $p=2$ & $(0,1)$ & 2 & $V^{-2}(\Dt)^2V^4$ & 2\\\midrule
hypotrochoid & $\langle\pairO3\,\cO_3\,\cO_p\,T_{p-3}\rangle$ & $p\ge5$ & $(1,0)$ & 0 & $(\Dt)^2$ & 3\\
& $\langle\pairO3\,\cO_3\,\cO_p\,T_{p-1}\rangle$ & $p\ge4$ & $(1,0)$ & 1 & $V^{-1}(\Dt)^2V$ & 4\\
& $\langle\pairO3\,\cO_3\,\cO_p\,T_{p+1}\rangle$ & $p\ge3$ & $(1,0)$ & 2 & $V^{-2}(\Dt)^2V^2$ & 4\\
& $\langle\pairO3\,\cO_3\,\cO_p\,T_{p+3}\rangle$ & $p\ge3$ & $(1,0)$ & 3 & $V^{-3}(\Dt)^2V^3$ & 3\\
& $\langle\pairO3\,\cO_3\,\cO_p\,T_{p+5}\rangle$ & $p\ge3$ & $(1,0)$ & 4 & $V^{-4}(\Dt)^2V^4$ & 2\\\bottomrule
\end{tabular}
\caption{The WI operators for the correlators of this paper, in the R-symmetry component $(\sigma,\tau)$ that we compute.
They are given by~\eqref{eq:ward}, and by~\eqref{eq:maxWI} for $\langle[\cO_2^2]\,\cO_2\,\cO_2\,T_4\rangle$.
The last column gives the degree of extremality $\kappa$ of the parent five-point function with weights $(n,n,n,p,q)$, where $n=2$ for the ellipse and $n=3$ for the hypotrochoid.}
\label{tab:families}
\end{table}

In all these correlators we use the component $(\sigma,\tau)=(1,0)$, except for $\langle[\cO_2^2]\,\cO_2\,\cO_2\,T_4\rangle$, for which we use the maximally charged component $(0,1)$.
We denote the correlator of primaries in this component by $\cC^{\rm CPO}_{[2^2]\,2\,2\,4}$.
In this case $\cH$ does not depend on $\sigma$ and $\tau$, so the component $(1,0)$ is $\cI(1,0)/\cI(0,1)=V^2$ times $\cC^{\rm CPO}_{[2^2]\,2\,2\,4}$, and~\eqref{eq:ward} with $k=0$, $\ell'=2$ and $m=2$ becomes
\be
\label{eq:maxWI}
\cC^{\rm desc}_{0,2}=\cD_2\big[V^2\,\cC^{\rm CPO}_{[2^2]\,2\,2\,4}\big]\,.
\ee

We do not derive these Ward identities here.
Instead, we parametrise them by the power of $V$ that accompanies $(\Dt)^2$, as in~\eqref{eq:ward}, and test them against independent CFT results.
We call the result of applying the WI operator to a CFT amplitude its Ward image.
For every correlator in Table~\ref{tab:families} the Ward image agrees with the supergravity amplitude, as an identity between rational functions of the two Mellin variables.
This includes the normalisation: the WI operator is built from $\tfrac14\Box$, and so are the descendant norms of Appendix~\ref{app:conv}.
For the connected parts the CFT input is the bootstrap result for the ellipse (Section~\ref{sec:22pp}) and the double-particle limit of the five-point amplitude for the hypotrochoid (Section~\ref{sec:CFTchecks}).
For the disconnected parts it is the second term of~\eqref{eq:mixing}, built from a known four-point function.
The disconnected parts therefore test the WI operators with $m=2$, $3$ and $4$ without input from the five-point amplitude, together with our treatment of the extremal vertex (Section~\ref{sec:ext}).

The WI operators are most easily applied in Mellin space.
We define the Mellin amplitude of the dynamical part of a four-point function of operators $O_i$ with dimensions $\Delta_i$ by~\cite{Mack:2009mi,Penedones:2010ue}
\be
\label{eq:canonical}
\big\langle O_1O_2O_3O_4\big\rangle_{\rm dyn}=\int\frac{\dd\delta_{12}\,\dd\delta_{14}}{(2\pi i)^2}\prod_{i<j}\Gamma(\delta_{ij})\,(x_{ij}^2)^{-\delta_{ij}}\,\cM(s,t,u)\,,
\ee
where $\sum_{j\ne i}\delta_{ij}=\Delta_i$ and
\be
\label{eq:deltas}
\begin{gathered}
\delta_{12}=\tfrac{\Delta_1+\Delta_2-s}{2}\,,\qquad \delta_{34}=\tfrac{\Delta_3+\Delta_4-s}{2}\,,\qquad \delta_{14}=\tfrac{\Delta_1+\Delta_4-t}{2}\,,\qquad \delta_{23}=\tfrac{\Delta_2+\Delta_3-t}{2}\,,\\
\delta_{13}=\tfrac{\Delta_1+\Delta_3-u}{2}\,,\qquad \delta_{24}=\tfrac{\Delta_2+\Delta_4-u}{2}\,,\qquad s+t+u=\textstyle\sum_i\Delta_i\,.
\end{gathered}
\ee
In our frame, after removing the factor $|x_2|^{-2\Delta_2}$, this becomes
\be
\label{eq:Mframe}
\cC(U,V)=\int\frac{\dd s\,\dd t}{4(2\pi i)^2}\,U^{-\delta_{34}}\,V^{-\delta_{14}}\prod_{i<j}\Gamma(\delta_{ij})\,\cM(s,t,u)\,.
\ee
On a monomial, one application of $\Dt$ lowers the exponents:
\be
\label{eq:shifts}
\Dt\big(U^\alpha V^\beta\big)=\alpha(\alpha+\beta+1)\,U^{\alpha-1}V^\beta+\beta(\alpha+\beta+1)\,U^\alpha V^{\beta-1}-\alpha\beta\,U^{\alpha-1}V^{\beta-1}\,.
\ee
After shifting the integration variables back, the WI operator therefore becomes a finite-difference operator on Mellin amplitudes, with rational coefficients and with shifts of the exponents of $U$ and $V$ by at most two units each.
We write $\cM^{\rm desc}_{k,\ell'}$ for the Mellin amplitude of the descendant correlator computed in supergravity, and $\cM^{\rm CPO}$ for the Mellin amplitude of the CPO correlator obtained by solving the Ward identity with $\cM^{\rm desc}_{k,\ell'}$ as input.

The Ward image of a CFT amplitude is unambiguous, but solving the Ward identity for $\cM^{\rm CPO}$ requires an ansatz.
We factor out the allowed poles and solve for the coefficients of a numerator polynomial of bounded degree.
The solution is unique up to homogeneous solutions of~\eqref{eq:ward}, which must be fixed by independent input.
We have found two homogeneous solutions, one for $\langle[\cO_3^2]\,\cO_3\,\cO_5\,T_2\rangle$ and one for $\langle[\cO_2^2]\,\cO_2\,\cO_2\,T_4\rangle$.

The first correlator is the lowest member, $p=5$, of the family $q=p-3$.
In this family the numerator has degree six in the two Mellin variables, with $28$ coefficients, in a shifted Gamma-function measure.
For general $p$ these coefficients are fixed uniquely, but at $p=5$ the rank of the linear system drops to $27$, and a constant numerator is a homogeneous solution.
We therefore continue the solution for general $p$ to $p=5$, and the result agrees with the independent CFT computation.
The second correlator is discussed in Section~\ref{sec:4224}.

We compare with the CFT in two ways.
We solve the Ward identity and compare $\cM^{\rm CPO}$ with the CFT amplitude, and we also compare the Ward image of the CFT amplitude with $\cM^{\rm desc}_{k,\ell'}$.
The second way needs no ansatz, but it cannot detect a term proportional to a homogeneous solution, since the WI operator annihilates it.
For $\langle[\cO_3^2]\,\cO_3\,\cO_5\,T_2\rangle$ the coefficient of this term is therefore tested only through the continuation in $p$.

\section{The ellipse}
\label{sec:ellipse}

We now present the results for the elliptical droplet, $n=2$, at order $\varepsilon^3$.
Through second order its dual state is~\eqref{eq:state2}, so the absolute normalisation of its correlators follows from~\cite{Turton:2025svk}.
By~\eqref{eq:zeta3}, the component of net charge $2$ of the response gives correlators with $[\cO_2^2]$ at the origin and $\bar\cO_2$ at infinity, and with the single-trace operator $T_q$ at $x_4$.
We denote the Mellin amplitude of the connected part of~\eqref{eq:mixing} by $\cM^{\rm con}$, and call it the connected amplitude.
We denote that of the disconnected part, without its coefficient $\mathsf a_q/N$, by $\cM^{\rm dis}$.
The supergravity results for the disconnected part, $\cM^{\rm desc,dis}$ and $\cM^{\rm CPO,dis}$, include this coefficient.
We consider two families of such correlators.
In the first, $\langle[\cO_2^2]\,\cO_2\,\cO_p\,T_p\rangle$ with $p\ge3$, the disconnected part has no Mellin amplitude, and we compare the connected part with the CFT, including its absolute normalisation.
In the second, $\langle[\cO_2^2]\,\cO_2\,\cO_p\,T_{p+2}\rangle$ with $p\ge2$, the connected part has no Mellin amplitude, and the result is entirely the disconnected part.

\subsection{The family \texorpdfstring{$q=p$}{q=p}}
\label{sec:22pp}

We take the source in the lowest-weight harmonic $Y^{(k,-k)}$ at $x_3$, and read off the response in the $SO(4)$-singlet harmonic $Y^{(k,2-k)}$ at $x_4$ by integration against its conjugate.
The descendant correlator has dimensions $(4,2,k+4,k+4)$ and $U(1)$ charges $(4,-2,-k,k-2)$.
The correlator of primaries, $\langle[\cO_2^2]\,\cO_2\,\cO_p\,T_p\rangle$, has weights $(4,2,p,p)$, with $p=k+2$, and charges $(4,-2,-p,p-2)$.
This is the component $(\sigma,\tau)=(1,0)$, where $\cI=V^2$.
For $k\ge3$ five intermediate KK modes contribute to the nested source,
\be
(\ell_I,\sm_I)\in\big\{(k+2,-k),\;(k,-k),\;(k+2,4-k),\;(k,4-k),\;(k-2,4-k)\big\}\,,
\ee
together with the contact terms from $\Box^{(2)}\Phi^{(1)}$ and $\Box^{(3)}\Phi^{(0)}$.
For $k=1,2$ only the members of this list with $\ell_I\ge|\sm_I|$ contribute.

Summing all contributions and converting the $D$-functions to Mellin space gives the Mellin amplitude of the descendant correlator, in the representation~\eqref{eq:Mframe} with $s+t+u=2k+14$,
\be
\label{eq:SG22pp}
\begin{aligned}
\cM^{\rm desc}_{k,k}(s,u)=\frac{k(k-1)}{\Gamma(k+4)}\bigg[&-\frac{(k+4)s-8}{s-4}
-\frac{8k(k+1)\,P(s)}{(k+3)(s-4)(s-2)(u-k-6)}\\
&+\frac{12k(k-1)}{(k+3)(u-k-4)}
+\frac{4\,Q_k(s)}{(k+3)(s-4)(s-2)(s+u-k-8)}\bigg]\,,
\end{aligned}
\ee
where
\be
P(s)=3s^2-18s+28\,,\qquad Q_k(s)=(k+2)(k+3)s^2-(10k^2+34k+28)s+24k^2+56k+32\,.
\ee
The apparent pole at $s=2$ cancels between terms, and the remaining poles are at $s=4$, $u=k+4$, $u=k+6$ and $t=k+6$.
At $k=1$ the factor $k-1$ is cancelled by the pole of the outgoing harmonic $Y^{(k,2-k)}$, as discussed in Appendix~\ref{app:low}, and~\eqref{eq:Ylims} gives $\cM^{\rm desc}_{1,1}=-2\big[\cM^{\rm desc}_{k,k}/(k-1)\big]_{k=1}$.

One of the five modes is extremal, but it does not contribute to the dynamical function.
For $k\ge3$ the mode $(\ell_I,\sm_I)=(k-2,4-k)$ has exchanged dimension $\Delta_I=k+2$, equal to $\Delta_4-n=(k+4)-2$, so it produces an isolated propagator~\eqref{eq:isolated}; at $k=1,2$ this mode is absent.
Nevertheless, as we now explain, the disconnected part has no Mellin amplitude in this family, so that~\eqref{eq:SG22pp} is entirely the connected part.

From the bulk side, a disconnected part would come from an isolated propagator ending on $x_1$, which would require an intermediate harmonic of degree $k-2$ and magnetic charge $-k$.
A harmonic of degree $k-2$ cannot carry this charge, so the sphere integral vanishes.
The extremal mode instead carries the charge $4-k$, so its isolated term ends on $x_2$.
The kernel to $x_2$ then appears with zero power, and integrating against the remaining three kernels gives a three-point power law, not a four-point Mellin amplitude.

From the CFT side, the disconnected part~\eqref{eq:mixing} comes from the contraction of one constituent of $[\cO_2^2]$ with the $T_2$ in the term $T_2T_{p-2}$ of $T_p$.
This leaves the lower correlator $\langle\cO_2\,\cO_2\,\cO_p\,\cO_{p-2}\rangle$.
For $p\ge4$ its degree of extremality is $\kappa_4=\frac12(2+2+(p-2)-p)=1$, so it is next-to-extremal and its dynamical Mellin amplitude vanishes at tree level.
At $p=3$ the contraction would require a weight-one operator, which is absent for $SU(N)$.
In either case the correlators with $T_p$ and with $\cO_p$ at $x_4$ have the same Mellin amplitude.

We now compare with the CFT result for the connected part.
The correlator $\langle[\cO_2^2]\,\cO_2\,\cO_p\,\cO_p\rangle$ was obtained in~\cite{Aprile:2026uxe}, where it was also compared with the double-particle limit of the five-point amplitude~\cite{Fernandes:2025eqe}.
For the weights needed here the five-point amplitude was obtained earlier in~\cite{Goncalves:2023oyx}.
Let $\cH^{\rm con}_{[2^2]\,2\,p\,p}$ be the coefficient of $N^{-3}$ in its reduced correlator at $(\sigma,\tau)=(1,0)$, given as a Mellin integral in~\cite[eq.~(3.74)]{Aprile:2026uxe}.\footnote{In the position-space form of $\cH^{\rm con}_{[2^2]\,2\,p\,p}$, \cite[eq.~(3.75)]{Aprile:2026uxe}, the operator $\partial_U^{\,p-3}$ should be $(-\partial_U)^{p-3}$. With this sign it agrees with the Mellin form.}
In our frame the connected part is $\cC^{\rm con}_{[2^2]\,2\,p\,p}=V\,U^{1-p}\,\cH^{\rm con}_{[2^2]\,2\,p\,p}$.
We apply to it the WI operator $\cD_1$, and find for all $k$ that
\be
\label{eq:Fk}
\cD_1\big[\cC^{\rm con}_{[2^2]\,2\,p\,p}\big]=F_{k,k}\,\cC^{\rm desc}_{k,k}\,,
\ee
where $\cC^{\rm desc}_{k,k}$ is the supergravity correlator with the Mellin amplitude~\eqref{eq:SG22pp}, and $F_{k,k}$ is the conversion factor~\eqref{eq:F}, fixed by the holographic dictionary.
We compare the two sides in Mellin space, where~\eqref{eq:Fk} is an identity between rational functions of $s$ and $u$.
We checked~\eqref{eq:Fk} symbolically in $k$, and also level by level for $k=1,\dots,11$.
The identity holds across all poles and the regular part, including the contact term.
It also tests the WI operator $\cD_1$ at all weights.

\subsection{The family \texorpdfstring{$q=p+2$}{q=p+2}}
\label{sec:4224}

Consider first the CFT expectation for the connected part, $\langle[\cO_2^2]\,\cO_2\,\cO_p\,\cO_{p+2}\rangle$.
Resolving the double particle gives the five-point function with weights $(2,2,2,p,p+2)$, whose degree of extremality is $\kappa=\frac12(2+2+2+p-(p+2))=2$.
Five-point functions with $\kappa\le2$ vanish in the free theory if the operator of largest weight is single-particle~\cite{Aprile:2020uxk}, and the corresponding near-extremal supergravity couplings were conjectured to vanish~\cite{DHoker:2000xhf}.
One therefore expects the connected part to vanish.
Indeed, as noted in~\cite[Section~3.2, footnote~3]{Aprile:2026uxe}, these correlators vanish altogether, including their free part, and in particular
\be
\label{eq:224sp}
\cM^{\rm con}_{[2^2]\,2\,p\,(p+2)}\,=\,0\qquad\text{for all }p\ge2\,.
\ee
The degree of extremality $\kappa_4=\frac12(4+2+p-(p+2))=2$ of the four primaries would by itself allow a dynamical contribution; the vanishing is instead consistent with the degree of extremality $\kappa=2$ of the parent five-point function.
Below we find its bulk counterpart for all $p$, at the level of Mellin amplitudes for $p\ge3$.

The correlator with the single-trace operator $T_{p+2}$ at $x_4$, however, also has the disconnected part~\eqref{eq:mixing}.
One constituent of $[\cO_2^2]$ contracts with the $T_2$ in the term $T_2T_p$ of $T_{p+2}$.
The remaining four operators form $\langle\cO_2\,\cO_2\,\cO_p\,\cO_p\rangle$, whose Mellin amplitude is non-zero.
For $p=2$ this factorisation was already found in supergravity in~\cite[eq.~(2.22)]{DHoker:2000xhf}, for the five-point function of $T_4$ and four $\cO_2$.
The exchange diagrams with an extremal vertex at $T_4$, treated by the same continuation in dimension, give $\frac4N\langle\cO_2\cO_2\rangle\langle\cO_2\cO_2\cO_2\cO_2\rangle$, up to permutations and products of three-point functions.
In their result the four-point function is the full supergravity one, with exchange and contact diagrams, and the quintic coupling vanishes by consistent truncation.
In the double-particle limit the two-point function becomes our $g_{14}^{\,2}$, and $4/N$, times $\sqrt2$ for the two constituents, becomes the mixing coefficient $\mathsf a_q/N=4\sqrt2/N$ of~\eqref{eq:mixing}.
We now show that the response of the dilaton gives this disconnected part, first for $p=2$, where we also obtain the correlator in position space, and then for all $p\ge3$ at the level of Mellin amplitudes.

For $p=2$, i.e.~$k=0$, we take the source in $Y^{(0,0)}$, the dilaton zero mode, and read off the response in the harmonic $Y^{(2,2)}$ by integration against its conjugate $Y^{(2,-2)}$, which carries the charge of the CFT operator.
The descendant dimensions are $(4,2,4,6)$, with charges $(4,-2,0,-2)$.
The corresponding CPOs have weights $(4,2,2,4)$ and maximal charges $(4,-2,2,-4)$.
This is the component $(\sigma,\tau)=(0,1)$, where $\cI=1$, and the WI operator is that of~\eqref{eq:maxWI}.
Four intermediate modes contribute, $(0,0)$, $(2,0)$, $(4,0)$ and $(4,4)$.
The mode $(0,0)$ is extremal, with $\Delta_I=4=\Delta_4-n=6-2$, and its isolated propagator ends on $x_1$, so it gives the disconnected part.

First, the sum of all exchange and contact terms without the isolated extremal propagator has a vanishing Mellin amplitude, which is the bulk counterpart of~\eqref{eq:224sp}.
Second, the isolated term alone gives the descendant amplitude, in the representation~\eqref{eq:Mframe},
\be
\label{eq:M4246}
\cM^{\rm desc,dis}_{0,2}\,=\,-\frac{16\big[3u^2-54u+3s(u-6)+220\big]}{15\,(s-4)(t-6)(t-8)}\,,\qquad s+t+u=16\,.
\ee
Here we use the analytic continuation in dimension of Section~\ref{sec:ext}, which gives $\ciso{}=\frac65$ at this vertex.
The amplitude~\eqref{eq:M4246} is not zero, so the operator at $x_4$ cannot be $\cO_4$.
Moreover, it has an exchange pole at $s=4$ with a non-zero residue, so no local contact interaction could remove it.

To identify the amplitude~\eqref{eq:M4246}, we solve the Ward identity~\eqref{eq:maxWI} for $\cM^{\rm CPO,dis}_{[2^2]\,2\,2\,4}$, using its form in Mellin space (Appendix~\ref{app:Kij}).
Within our ansatz, the solution of the Ward identity is
\be
\label{eq:MP4224}
\cM^{\rm CPO,dis}_{[2^2]\,2\,2\,4}\,=\,\frac{4(u-6)^2(u-8)}{15\,(s-4)(t-2)(t-4)(t-6)}+\frac{c}{(s-4)(t-2)(t-4)(t-6)}\,,\qquad s+t+u=12\,.
\ee
The second term is a homogeneous solution: it is annihilated by the WI operator, and $c$ must be fixed by independent input.
We fix $c$ by comparing with the supergravity result of~\cite[eq.~(2.22)]{DHoker:2000xhf} quoted above.
This requires $c=0$, and in position space we obtain a single $D$-function,
\be
\cC^{\rm CPO,dis}_{[2^2]\,2\,2\,4}\,=\,-\frac{2}{15}\,V^{-2}\,\bD_{2422}(U,V)\,.
\ee
Here $\bD_{2422}$ is the function that appears in $\langle\cO_2\cO_2\cO_2\cO_2\rangle$~\cite{Arutyunov:2000py}, and $V^{-2}$ is, in our frame, the two-point function $g_{14}^{\,2}$.
As we show below, the Ward image of the disconnected part of~\eqref{eq:mixing}, with the mixing coefficient, equals~\eqref{eq:M4246}.
This comparison does not depend on $c$, since the WI operator annihilates the second term of~\eqref{eq:MP4224}.

With $\cP_{[2^2]\,2\,2\,4}=g_{12}^2g_{34}^2g_{14}^2$ we have $\cC^{\rm CPO}_{[2^2]\,2\,2\,4}=U^{-2}V^{-2}\cH_{[2^2]\,2\,2\,4}$.
The correlator with $T_4$ at $x_4$ and its connected part are then
\be
\label{eq:H4224}
\cH_{[2^2]\,2\,2\,4}=-\frac{2}{15}\,U^2\bD_{2422}\,,\qquad
\cH^{\rm con}_{[2^2]\,2\,2\,4}=0\,,
\ee
both at $(\sigma,\tau)=(0,1)$, in the supergravity normalisation and with $c=0$ in~\eqref{eq:MP4224}.
The disconnected part is proportional to $\langle\cO_2\cO_2\cO_2\cO_2\rangle$, and the connected part vanishes, as required by~\eqref{eq:224sp}.
Converted to unit-normalised operators (Appendix~\ref{app:norm}), the disconnected part is $-16\sqrt2\,N^{-3}U^2\bD_{2422}=\frac{\mathsf a_q}{N}\,\cH_{2222}$, with $\mathsf a_q=4\sqrt2$ as in~\eqref{eq:mixing} and $\cH_{2222}=-\frac{4}{N^2}U^2\bD_{2422}$.

We now turn to the family for all $p\ge3$.
We keep the source in $Y^{(k,-k)}$ at $x_3$, as in Section~\ref{sec:22pp}, and read off the response in the harmonic $Y^{(k+2,2-k)}$ at $x_4$, by integration against its conjugate.
The descendant dimensions are $(4,2,k+4,k+6)$, with charges $(4,-2,-k,k-2)$.
The corresponding CPOs have weights $(4,2,p,p+2)$, with $p=k+2$, and charges $(4,-2,-p,p-2)$.
This is the component $(\sigma,\tau)=(1,0)$, where $\cI=V^2$, and the WI operator is that of~\eqref{eq:ward} with $m=2$.
In this component the disconnected part of~\eqref{eq:mixing}, with $n=2$ and $q=p+2$, is $\mathsf a_q/N$ times $g_{14}^{\,2}\,\langle\cO_2\,\cO_2\,\cO_p\,\cO_p\rangle$, where $\mathsf a_q=2\sqrt{p(p+2)}$.

The bulk calculation gives the same structure as for $p=2$, now at the level of Mellin amplitudes.
First, the sum of all exchange and contact terms without the isolated extremal propagator has a vanishing Mellin amplitude, identically in $p$ for $p\ge6$ and level by level for $p=3,4,5$, which is the bulk counterpart of~\eqref{eq:224sp}.
Second, the isolated propagator ends on the double particle at $x_1$, and, once converted to unit-normalised operators (Appendix~\ref{app:norm}), its Mellin amplitude equals the Ward image of the Mellin amplitude of the disconnected part above, built from the tree-level correlator $\langle\cO_2\,\cO_2\,\cO_p\,\cO_p\rangle$.
This is an identity between rational functions of the two Mellin variables with no free constant, and it holds identically in $p$ for $p\ge6$ and level by level for $p=3,4,5$.
For all $p\ge2$ the Mellin amplitude of the response is therefore that of the correlator with the single-trace operator $T_{p+2}$ at $x_4$, including the mixing coefficient.

\section{The hypotrochoid}
\label{sec:hypo}

We now turn to the hypotrochoid, $n=3$, at order $a^3$.
We take its dual state through order $a^2$ to be~\eqref{eq:state3}; the coefficient of $[\cO_3^2]$ follows from large-$N$ factorisation, and the absence of $\cO_6$ is the postulate of Section~\ref{sec:droplets}, which we test below.
By~\eqref{eq:zeta3}, the component of net charge $3$ of the response then gives the correlators $\langle[\cO_3^2]\,\cO_3\,\cO_p\,T_q\rangle$, with $[\cO_3^2]$ at the origin and $\bar\cO_3$ at infinity.

\subsection{Five infinite families}
\label{sec:five}

We fix the source in $Y^{(k,-k)}$ at $x_3$, with $k\ge3$.
The component of net charge $3$ of the cubic response has magnetic charge $3-k$.
We read it off in the $SO(4)$-singlet harmonics $Y^{(\ell',\,3-k)}$, by integration against their conjugates $Y^{(\ell',\,k-3)}$.
The descendant charges are $(6,-3,-k,k-3)$ in all cases.
The corresponding CPOs have weights $(6,3,p,q)$, with $p=k+2$, and charges $(6,-3,-p,p-3)$.
This is the component $(\sigma,\tau)=(1,0)$, where $\cI=V^2$.
In it $[\cO_3^2]$, $\cO_3$ and $\cO_p$ are maximally charged, and $T_q$ carries charge $p-3$.

Charge conservation and the degree of the harmonics allow seven outgoing degrees,
\be
\ell'\,\in\,\{k-3,\;k-1,\;k+1,\;k+3,\;k+5,\;k+7,\;k+9\}\,.
\ee
In the two highest degrees, $\ell'=k+7$ and $\ell'=k+9$, i.e.~$q=p+7$ and $q=p+9$, the Mellin amplitudes vanish, both in supergravity and in the CFT.
This leaves five non-trivial families, $\ell'=k-3,k-1,k+1,k+3,k+5$, whose outgoing primaries have weights $q=\ell'+2=p+2m-3$ with $m=0,\dots,4$.
We label the families by $q$.
The five families, their WI operators and their degrees of extremality are listed in Table~\ref{tab:families}.

The degree of extremality of the parent five-point function $\langle\cO_3\cO_3\cO_3\cO_p\cO_q\rangle$ is $\kappa=\frac12(9+p-q)$ for $q\ge p$, and $\kappa=\frac12(9+q-p)$ for $q<p$.
It takes the values $3,4,4,3,2$ in the five families.
Single-particle five-point functions with $\kappa\le2$ vanish in the free theory~\cite{Aprile:2020uxk}.
In the last family, $q=p+5$, which has $\kappa=2$, we find in Section~\ref{sec:k9} that the connected amplitude vanishes.
In the other four families it does not.

The CFT prediction for the connected parts is the double-particle limit of the five-point amplitude of~\cite{Fernandes:2025eqe}, which we have taken for these weights by the method of~\cite[Section~5.2 and Appendix~C]{Aprile:2026uxe}, and which we call the five-point limit.

We next ask in which of the five families the disconnected part has a Mellin amplitude.
By the discussion of Section~\ref{sec:ext}, an isolated propagator ending on $x_1$ requires an intermediate harmonic of magnetic charge $-k$, whose degree must be $\Delta_I-4=\ell'-3$.
In the first three families this degree is smaller than $k$, so the required harmonic does not exist.
At $\ell'=k+3$ and $\ell'=k+5$, the families $q=p+3$ and $q=p+5$, the intermediate degrees are $k$ and $k+2$, and the disconnected part is present.
There is also a branch with intermediate charge $6-k$, whose isolated term ends on $x_2$ and yields only a three-point power law, with no four-point Mellin amplitude, as for the ellipse.
Consequently, in the R-symmetry component that we compute, the correlators with $T_q$ and with $\cO_q$ at $x_4$ have the same Mellin amplitude in the families $q=p-3$, $q=p-1$ and $q=p+1$, while in the families $q=p+3$ and $q=p+5$ the correlator with $T_q$ has in addition the disconnected part~\eqref{eq:mixing} with $n=3$.

We present the results in Mellin space.
As for the ellipse, $\cM^{\rm desc}_{k,\ell'}$ and $\cM^{\rm CPO}$ are in the supergravity normalisation; multiplying them by the factor $F_{k,\ell'}$ of~\eqref{eq:F} converts them to unit-normalised operators.
The CFT amplitudes $\cM^{\rm con}$ and $\cM^{\rm dis}$ are given as coefficients of $N^{-3}$ and $N^{-2}$, respectively, for unit-normalised operators.
In our component we choose the propagator monomial
\be
\label{eq:Pmode3}
\cP_m=g_{12}^{\,6-m-\omega_m}\,g_{13}^{\,\omega_m}\,g_{14}^{\,m}\,g_{24}^{\,m+\omega_m-3}\,g_{34}^{\,p-\omega_m}\,,\qquad \omega_m=\max(3-m,0)\,,
\ee
so that $\cH_{[3^2]\,3\,p\,q}=U^{p-\omega_m}V^{m-2}\,\cC^{\rm CPO}_{[3^2]\,3\,p\,q}$ in our frame.
For the primary correlator the variables~\eqref{eq:deltas} are
\be
\delta_{12}=\tfrac{9-s}{2}\,,\qquad \delta_{14}=\tfrac{6+q-t}{2}\,,\qquad \delta_{34}=\tfrac{p+q-s}{2}\,,\qquad s+t+u=9+p+q\,.
\ee
The reduced correlator then follows from~\eqref{eq:Mframe}, multiplied by $U^{p-\omega_m}V^{m-2}$,
\be
\label{eq:Hmellin}
\cH_{[3^2]\,3\,p\,q}(U,V)=\int\frac{\dd s\,\dd t}{4(2\pi i)^2}\,U^{p-\omega_m-\delta_{34}}\,V^{m-2-\delta_{14}}\prod_{i<j}\Gamma(\delta_{ij})\,\cM^{\rm CPO}_{[3^2]\,3\,p\,q}(s,t,u)\,.
\ee
The connected amplitudes in this convention, obtained by solving the Ward identity~\eqref{eq:ward} with the supergravity amplitudes $\cM^{\rm desc}_{k,\ell'}$ as input, are given in Appendix~\ref{app:mode-three-formulas}.
The symbolic computation in $k$ assumes $k\ge6$, where the intermediate charge $6-k$ is not positive; at $k=3,4,5$ we computed each level separately, and the closed forms of Appendix~\ref{app:mode-three-formulas} hold for all $k\ge3$.
Together with the disconnected parts below, they give the full amplitudes $\cM^{\rm CPO}_{[3^2]\,3\,p\,q}$ of the correlators with $T_q$ at $x_4$.

In the first three families, $q=p-3$, $q=p-1$ and $q=p+1$, $\cM^{\rm CPO}_{[3^2]\,3\,p\,q}$ is entirely the connected amplitude.
This holds for $p\ge5$, $p\ge4$ and $p\ge3$ respectively, including $p=5$ in the family $q=p-3$, at which the linear system for solving the Ward identity loses rank.
The simplest of these amplitudes is that of the family $q=p-3$, which up to normalisation depends on $k$ only through $t-k$ and $u-k$,
\be
\cM^{\rm CPO}_{[3^2]\,3\,p\,(p-3)}\propto\frac{(t-k-5)^2(t-k-7)\,\Pi_1(s,t-k)}{(s-5)(s-7)(u-k)(u-k-4)(u-k-6)}\,,\qquad s+t+u=2k+10\,,
\ee
where $\Pi_1$ is a quadratic polynomial.

At $p=2,3,4$ the correlators follow from the general-$k$ amplitudes by a limit in $k$, which we describe in Appendix~\ref{app:low}.
We start the ranges for the families $q=p+3$ and $q=p+5$ from $p=3$.
It remains to identify the disconnected parts of the last two families, $q=p+3$ and $q=p+5$.

\subsection{The family \texorpdfstring{$q=p+3$}{q=p+3}}
\label{sec:k7}

For $\ell'=k+3$ the outgoing descendant has dimension $k+7$, and the corresponding primary has weight $q=p+3$.
We compute the correlator
\be
\big\langle[\cO_3^2](x_1)\,\cO_3(x_2)\,\cO_p(x_3)\,T_{p+3}(x_4)\big\rangle\,,\qquad p=k+2\,,
\ee
which has both a connected and a disconnected part.
The parent five-point function of the connected part has $\kappa=3$.
This does not force the connected part to vanish, and indeed it does not vanish.
The disconnected part is present because an internal vertex is extremal.
For $k\ge3$ the intermediate harmonics $(\ell_I,\sm_I)=(k,-k)$ and $(k,6-k)$ have $\Delta_I=k+4$, so $\Delta_4=k+7=\Delta_I+3$ saturates~\eqref{eq:extremal}.
The isolated propagator of the branch $\sm_I=-k$ ends on $x_1$, and gives the disconnected part.

Let us first state the CFT prediction.
By~\eqref{eq:mixing} with $n=3$ and $q=p+3$,
\be
\label{eq:k7mix}
\big\langle[\cO_3^2]\,\cO_3\,\cO_p\,T_{p+3}\big\rangle
=\big\langle[\cO_3^2]\,\cO_3\,\cO_p\,\cO_{p+3}\big\rangle
+\frac{\mathsf a_q}{N}\,g_{14}^{\,3}\,\big\langle\cO_3\,\cO_3\,\cO_p\,\cO_p\big\rangle+\dots\,,
\ee
where $\mathsf a_q=\sqrt2\,\sqrt{3p(p+3)}$.
Both terms have a non-zero Mellin amplitude, of order $N^{-3}$.
The second term, the disconnected part, contains $\langle\cO_3\cO_3\cO_p\cO_p\rangle$.
In the component $(\sigma,\tau)=(1,0)$ this correlator was computed in supergravity in~\cite{Turton:2025cnn}, and an expression for it was derived earlier in~\cite{Aprile:2017xsp} from the Mellin amplitudes of~\cite{Rastelli:2016nze,Rastelli:2017udc}.

Multiplication by $(x_{14}^2)^{-3}$ shifts $\delta_{14}$ by three units.
For the Mellin amplitude $\cM_{33pp}$ of $\langle\cO_3\cO_3\cO_p\cO_p\rangle$, the formula~\eqref{eq:Mdis} of Appendix~\ref{app:norm}, with $n=3$, gives
\be
\label{eq:lowerM}
\cM^{\rm dis}_{[3^2]\,3\,p\,(p+3)}(s,t,u)\,=\,\frac{\Gamma(b)}{\Gamma(b+3)}\,\cM_{33pp}(s-3,t,u-3)\,,\qquad b=\frac{3+p-t}{2}\,.
\ee
For unit-normalised operators this gives
\be
\label{eq:Gk}
\cM^{\rm dis}_{[3^2]\,3\,p\,(p+3)}=-\frac{12\,p\,(t-k-5)}{(t-k-9)\,\Gamma(k)}\bigg[\frac{1}{(s-7)(u-k-4)}+\frac{1}{k\,(s-5)(u-k-6)}\bigg]\,.
\ee
Here $s+t+u=2k+16$.
The factor $3p$ is $\sqrt{p_1p_2p_3p_4}$ for the weights $(3,3,p,p)$ (Section~\ref{sec:states}).
The pole at $t=k+9$, that is $t=q+4$, comes from the two-point function $g_{14}^{\,3}$.

We now turn to the bulk result.
The amplitude $\cM^{\rm CPO}_{[3^2]\,3\,p\,(p+3)}$ also has a pole at $t=q+4$, which is absent from the connected amplitude.
For each $p\ge5$ it satisfies the exact identity
\be
\label{eq:kp7}
F_{k,k+3}\,\cM^{\rm CPO}_{[3^2]\,3\,p\,(p+3)}=\cM^{\rm con}_{[3^2]\,3\,p\,(p+3)}+\mathsf a_q\,\cM^{\rm dis}_{[3^2]\,3\,p\,(p+3)}\,,
\ee
where $\cM^{\rm CPO}$ solves the Ward identity with the supergravity amplitude $\cM^{\rm desc}_{k,k+3}$ as input, $\cM^{\rm con}$ comes from the five-point limit, and $\cM^{\rm dis}$ is given in~\eqref{eq:Gk}.
The two distinct Mellin structures test the connected part and determine $\mathsf a_q$ separately for $p\ge5$, and we have verified the identity level by level for $p=5,\dots,9$ and identically in $p$ for $p\ge8$ (Section~\ref{sec:CFTchecks}).
Applying the WI operator to both sides gives the corresponding identity for the descendant amplitude computed in the bulk, as described in Section~\ref{sec:WI}.

The disconnected part can also be identified in position space.
The WI operator sends the CPO disconnected part onto the isolated term of the descendant amplitude.
Solving the Ward identity for this term alone gives
\be
\label{eq:lower33}
\cC^{\rm CPO,dis}_{[3^2]\,3\,p\,(p+3)}\,=\,\frac{k\,n_k}{V^3}\,\cC_{33pp}\,,\qquad
n_k=\frac{2(k-1)(k-2)}{(k+1)(k+2)(k+3)^2(k+4)(k+6)\,\Gamma(k)}\,.
\ee
Here $\cC_{33pp}=V^2U^{-p}\cH_{33pp}$, with
\be
\label{eq:H33}
\cH_{33pp}=U^p\bigg[\bD_{p-1,p+2,2,3}+\frac{\bD_{p,p+2,2,2}}{p-2}+\frac{p-1}{p-2}\,\bD_{p,p+2,3,3}\bigg]
\ee
at $(\sigma,\tau)=(1,0)$.
This is the reduced correlator of $\langle\cO_3\cO_3\cO_p\cO_p\rangle$ of~\cite{Aprile:2017xsp,Turton:2025cnn}.
The factor $V^{-3}$ in~\eqref{eq:lower33} is the two-point function $g_{14}^{\,3}$, since in~\eqref{eq:Pmode3} we have $\cP_3=g_{14}^{\,3}\,(g_{12}^3\,g_{34}^p)$, and the factor in parentheses is the external prefactor of $\langle\cO_3\cO_3\cO_p\cO_p\rangle$.
All three $\bD$-function coefficients in~\eqref{eq:H33} agree term by term with the known position-space form of $\langle\cO_3\cO_3\cO_p\cO_p\rangle$.
Acting back with the WI operator also reproduces the contact term of the lower descendant amplitude.\footnote{In the supergravity Mellin amplitude in~\cite[eq.~(4.3) of v2]{Turton:2025cnn}, there is a transcription typo. The term $-29k-3$ should read $-29k-23$.}
We therefore have, in the supergravity normalisation and up to terms with no Mellin amplitude,
\be
\label{eq:Hk7}
\cH_{[3^2]\,3\,p\,(p+3)}=\cH^{\rm con}_{[3^2]\,3\,p\,(p+3)}+k\,n_k\,\cH_{33pp}\,.
\ee

The connected part $\cH^{\rm con}_{[3^2]\,3\,p\,(p+3)}$ is non-zero.
The two forms of the disconnected part agree: transformed to Mellin space and multiplied by $F_{k,k+3}$, the second term of~\eqref{eq:Hk7} gives $\mathsf a_q\,\cM^{\rm dis}_{[3^2]\,3\,p\,(p+3)}$, the second term of~\eqref{eq:kp7}.
This is an identity between rational functions.
The Mellin integrals of the three $\bD$-functions in~\eqref{eq:H33} have different contours, so at separated points~\eqref{eq:Hk7} can also receive residues at the poles between them, which have no Mellin amplitude but need not be pure powers.

The coefficient of the disconnected part tests that the operator at $x_4$ is the single-trace operator $T_q$, since for the single-particle operator $\cO_q$ it would vanish.
Since the connected part in~\eqref{eq:kp7} has unit coefficient, $\mathsf a_q$ is the ratio of the coefficients of the two terms, and it does not depend on the normalisation of the state or of the light legs.
For unit-normalised operators~\eqref{eq:k7mix} predicts
\be
\label{eq:alpharatio}
\mathsf a_q=\sqrt2\,\sqrt{3(q-3)q}\,,\qquad q=p+3\,.
\ee
For general $p$, the supergravity value of $\mathsf a_q$ equals~\eqref{eq:alpharatio} identically in $p$ for $p\ge5$.
The same holds at $p=3$ and $p=4$, where the supergravity amplitude is the limit in $k$ of the general one.
It is again of the form~\eqref{eq:kp7}, with $\mathsf a_q=6\sqrt3$ and $2\sqrt{42}$ respectively, as~\eqref{eq:alpharatio} predicts.

It remains to discuss the second extremal branch.
For $k\ge3$ both extremal modes $(k,-k)$ and $(k,6-k)$ appear in this family.
Only the isolated term of the branch $(k,-k)$ has a four-point Mellin amplitude.
The projected current of the branch $(k,6-k)$ contains only terms with no power of the propagator to $x_2$.
These reduce to three-point integrals, and the isolated term, whose background leg ends on $x_2$, is proportional to the pure power $U^{-k-1}V^{-3}$, which has no four-point Mellin amplitude.

In this family the response of the ten-dimensional dilaton therefore gives both parts of the correlator with the single-trace operator $T_q$ at $x_4$, and the disconnected part has the mixing coefficient $\mathsf a_q/N$ of~\eqref{eq:mixing}.
Removing it leaves the correlator with the single-particle operator $\cO_q$.
This agrees with~\cite{DHoker:1999jke}, where extremal three-point functions with two KK modes of the dilaton were computed with the same continuation in dimension, and supergravity fields were also found to couple to single-trace operators.

\subsection{The family \texorpdfstring{$q=p+5$}{q=p+5}}
\label{sec:k9}

The largest outgoing harmonic with a non-zero Mellin amplitude has degree $k+5$ and magnetic charge $3-k$.
The corresponding outgoing descendant has dimension $k+9$, and its primary has weight $q=p+5$.
We therefore compute the correlator
\be
\label{eq:k9-corr}
\big\langle[\cO_3^2](x_1)\,\cO_3(x_2)\,\cO_p(x_3)\,T_{p+5}(x_4)\big\rangle\,,\qquad p=k+2\,,
\ee
in the component $(\sigma,\tau)=(1,0)$.

Consider first the connected part of~\eqref{eq:k9-corr}.
Resolving the double particle $[\cO_3^2]$ into its two constituents relates it to the five-point function of single-particle operators with weights $(3,3,3,p,p+5)$.
Its degree of extremality is
\be
\kappa=\tfrac12\big(3+3+3+p-(p+5)\big)=2\,.
\ee
The five-point limit gives zero for this correlator, for all $p$:
\be
\label{eq:k9-sp}
\cM^{\rm con}_{[3^2]\,3\,p\,(p+5)}\,=\,0\,,\qquad p\ge3\,.
\ee

Consider next the disconnected part.
Specialising~\eqref{eq:mixing} to $n=3$ and $q=p+5$ gives
\be
\label{eq:k9-mix}
\big\langle[\cO_3^2]\,\cO_3\,\cO_p\,T_{p+5}\big\rangle
\,=\,\big\langle[\cO_3^2]\,\cO_3\,\cO_p\,\cO_{p+5}\big\rangle
+\frac{\mathsf a_q}{N}\,g_{14}^{\,3}\,\big\langle\cO_3\,\cO_3\,\cO_p\,\cO_{p+2}\big\rangle+\dots\,,
\ee
where $\mathsf a_q=\sqrt2\,\sqrt{3(p+2)(p+5)}$, and the first term on the right has zero Mellin amplitude by~\eqref{eq:k9-sp}.
The lower correlator has a non-zero Mellin amplitude, since its degree of extremality $\kappa_4=\tfrac12(3+3+p-(p+2))=2$ is above the next-to-extremal value.
The Mellin amplitude of the correlator with $T_{p+5}$ at $x_4$ is therefore non-zero, and consists entirely of the second term.

We split the projected cubic source into the contributions of the two extremal intermediate harmonics, $(\ell_I,\sm_I)=(k+2,-k)$ and $(k+2,6-k)$, and the remaining exchange and contact terms.
First, all terms other than the isolated extremal propagator cancel identically, as a rational function of the two Mellin variables at symbolic $p\ge8$ and level by level at $p=5,6,7$, which is the bulk counterpart of~\eqref{eq:k9-sp}.
At $p=3,4$ the same follows from the limit in $k$.
Second, the branch $(k+2,6-k)$ has zero four-point Mellin amplitude.
As in Section~\ref{sec:k7}, its isolated term has no power of the propagator to $x_2$, and it integrates to a three-point structure.
Third, the branch $(k+2,-k)$ produces $39$ contact terms involving all four boundary points, and their sum reproduces the descendant Mellin amplitude.
Solving the Ward identity~\eqref{eq:ward} with $m=4$ gives a short CPO amplitude.
With $s+t+u=2k+18$, it reads
\be
\label{eq:k9-mellin}
\begin{gathered}
\cM^{\rm CPO,dis}_{[3^2]\,3\,p\,(p+5)}\,=\,-\frac{4C_k\,(t-k-5)}{(s-7)(t-k-11)(u-k-6)}\,,
\\
C_k\,=\,\frac{2(k-1)(k-2)}{(k+2)(k+3)^2(k+5)(k+6)(k+8)\,\Gamma(k)}\,.
\end{gathered}
\ee

Inverting~\eqref{eq:Mdis} with $n=3$ and $q=p+5$ removes the two-point function $g_{14}^{\,3}$.
In the variables $s'=s-3$ and $u'=u-3$ of the lower correlator, with $s'+t+u'=2k+12$, this leaves
\be
\frac{C_k}{2}\,\frac{(t-k-5)(t-k-7)(t-k-9)}{(s'-4)(u'-k-3)}\,,
\ee
which is the Mellin dependence of the tree-level $\langle\cO_3\cO_3\cO_p\cO_{p+2}\rangle$ in the component $(\sigma,\tau)=(1,0)$.
The pole of~\eqref{eq:k9-mellin} at $t=k+11$, that is $t=q+4$, comes from the two-point function $g_{14}^{\,3}$, as in the family $q=p+3$.

The amplitude~\eqref{eq:k9-mellin} also excludes an admixture of $\cO_6$ in the dual state (Section~\ref{sec:droplets}).
Such an admixture would add $\langle\cO_6\,\cO_3\,\cO_p\,\cO_{p+5}\rangle$ to the response, with a coefficient that does not depend on $p$.
In the state, the coefficient of $\cO_6$ would be of order $Na^2$, like that of $\cO_4$ for the ripple~\cite{Turton:2025svk}.
This is smaller by a factor $1/N$ than the coefficient of $[\cO_3^2]$, but $\langle\cO_6\,\cO_3\,\cO_p\,\cO_{p+5}\rangle$ is larger by a factor $N$ than $\langle[\cO_3^2]\,\cO_3\,\cO_p\,T_{p+5}\rangle$, so both would contribute at the order we compute.
The correlator $\langle\cO_6\,\cO_3\,\cO_p\,\cO_{p+5}\rangle$ has the same weights as~\eqref{eq:k9-corr}, and in the component $(\sigma,\tau)=(1,0)$ the general formula of~\cite{Rastelli:2016nze,Rastelli:2017udc} gives
\be
\label{eq:O6amp}
\cM_{6\,3\,p\,(p+5)}\,\propto\,\frac{(t-k-5)(t-k-13)(t-k-15)}{(s-7)(u-k-6)}\,.
\ee
Its ratio to~\eqref{eq:k9-mellin} is proportional to $(t-k-11)(t-k-13)(t-k-15)$, which is not constant, so the two amplitudes are linearly independent for every $p\ge3$.
Since the response is proportional to the disconnected part alone, the coefficient of $\cO_6$ must vanish at leading order in large $N$, whatever the normalisation of the state.
The same argument in the ellipse family $q=p+2$ excludes an admixture of $\cO_4$, in agreement with the known state~\eqref{eq:state2}.

In position space, and up to terms with no Mellin amplitude, the connected part and the full correlator are, in the supergravity normalisation,
\be
\label{eq:k9-result}
\begin{gathered}
\cH^{\rm con}_{[3^2]\,3\,p\,(p+5)}=0\,,\\
\cH_{[3^2]\,3\,p\,(p+5)}=-C_k\,U^pV\,\bD_{p,p+4,3,3}(U,V)\,,\qquad(\sigma,\tau)=(1,0)\,.
\end{gathered}
\ee
The single $\bD$-function in~\eqref{eq:k9-result} is $\langle\cO_3\cO_3\cO_p\cO_{p+2}\rangle$ multiplied by $g_{14}^{\,3}$.

Although the family $q=p+5$ contains no new five-particle dynamics, it tests the method.
All bulk terms other than the isolated propagator must cancel, which they do for every $p\ge3$.
The isolated propagator must then give the disconnected part with the mixing coefficient, which we test next.

Since the connected amplitude vanishes, there is no second amplitude in the same channel against which to divide, and the ratio test~\eqref{eq:alpharatio} of the family $q=p+3$ is not available.
The coefficient of the disconnected part can nevertheless be tested in absolute normalisation.
The lower amplitude, that of $\langle\cO_3\cO_3\cO_p\cO_{p+2}\rangle$, follows from the general formula of~\cite{Rastelli:2016nze,Rastelli:2017udc}.
Without its coefficient $\mathsf a_q/N$, the disconnected part has the Mellin amplitude
\be
\label{eq:k9-dt}
\cM^{\rm dis}_{[3^2]\,3\,p\,(p+5)}\,=\,-\frac{12\sqrt{p(p+2)}}{k\,\Gamma(k)}\,\frac{t-k-5}{(s-7)(t-k-11)(u-k-6)}\,,
\ee
where $3\sqrt{p(p+2)}$ is $\sqrt{p_1p_2p_3p_4}$ for the weights $(3,3,p,p+2)$.
Converting the supergravity result~\eqref{eq:k9-mellin} to unit-normalised operators, we find
\be
\label{eq:k9-abs}
F_{k,k+5}\,\cM^{\rm CPO,dis}_{[3^2]\,3\,p\,(p+5)}\,=\,\mathsf a_q\,\cM^{\rm dis}_{[3^2]\,3\,p\,(p+5)}\,,\qquad \mathsf a_q\,=\,\sqrt2\,\sqrt{3(q-3)q}\,,\qquad q=p+5\,,
\ee
identically in $p$ for all $p\ge5$, and also at $p=3$ and $p=4$.
This is the prediction of~\eqref{eq:k9-mix}.

\subsection{Comparison with the double-particle limit of the five-point amplitude}
\label{sec:CFTchecks}

We now compare the supergravity amplitudes with the five-point limit.
Converted to unit-normalised operators, the limit gives $\cM^{\rm con}$ in the component $(\sigma,\tau)=(1,0)$ computed in the bulk.
The supergravity amplitude is converted by the factor $F_{k,\ell'}$ of~\eqref{eq:F}, and no constant is fitted.

Table~\ref{tab:checks} lists the comparisons.
In each of them the two results agree as rational functions of both Mellin variables.
We checked this separately for each $p$ up to $p=9$, and for $p\ge8$ also with $p$ kept symbolic.
At $p=3,4$ the supergravity amplitude is continued from general $k$, as described in Appendix~\ref{app:low}.
In the family $q=p+5$ the five-point limit gives zero for all $p$, in every R-symmetry component.

The agreement includes the absolute normalisation, and therefore also confirms the coefficient of $[\cO_3^2]$ in the state~\eqref{eq:state3}.
Since the comparisons also use the projected Ward identities and the five-point amplitude, they test the state together with these inputs.

At $p=3$ there is a further check, which does not use the five-point amplitude.
The operators at $x_2$ and $x_3$ are then both $\cO_3$, so the amplitude must be symmetric under their exchange, $s\leftrightarrow u$.
This is not manifest in the bulk calculation, where the operator at $x_2$ comes from the background and the one at $x_3$ from the probe.
The supergravity amplitudes at $p=3$ have this symmetry for $q=4$, $6$ and $8$, including the disconnected parts.
The simplest example, for unit-normalised operators and with $s+t+u=16$, is
\be
\label{eq:M334}
\begin{aligned}
&\cM^{\rm con}_{[3^2]\,3\,3\,4}\,=\,-\frac{3\sqrt2\,(t-6)}{(s-5)(s-7)(u-5)(u-7)}\\
&\qquad\times\big[3(s^3+u^3)+5su(s+u)-46(s^2+u^2)-84su+292(s+u)-760\big]\,.
\end{aligned}
\ee
In this correlator $\cH$ does not depend on $\sigma$ and $\tau$, so~\eqref{eq:M334} determines it completely.
Similarly, for $(p,q)=(4,3)$ the correlator is symmetric under the exchange of the two operators $\cO_3$ at $x_2$ and $x_4$.

\begin{table}[t]
\centering\small
\renewcommand{\arraystretch}{1.3}
\begin{tabular}{@{}cll@{}}
\toprule
Family & Values of $p$ & Statement verified\\\midrule
$q=p-3$ & all $p\ge5$ & $F_{k,\ell'}\,\cM^{\rm CPO}=\cM^{\rm con}$\\
$q=p-1$ & all $p\ge4$ & $F_{k,\ell'}\,\cM^{\rm CPO}=\cM^{\rm con}$\\
$q=p+1$ & all $p\ge3$ & $F_{k,\ell'}\,\cM^{\rm CPO}=\cM^{\rm con}$\\
$q=p+3$ & all $p\ge3$ & $F_{k,\ell'}\,\cM^{\rm CPO}=\cM^{\rm con}+\mathsf a_q\,\cM^{\rm dis}$\\
$q=p+5$ & all $p\ge3$ & $\cM^{\rm con}=0$, $\;F_{k,\ell'}\,\cM^{\rm CPO}=\mathsf a_q\,\cM^{\rm dis}$\\\bottomrule
\end{tabular}
\caption{Comparisons between the supergravity amplitudes and the double-particle limit of the five-point amplitude for the hypotrochoid.
Here $F_{k,\ell'}\,\cM^{\rm CPO}$ is the amplitude obtained from supergravity, converted to unit-normalised operators, and $\cM^{\rm dis}$ is given in~\eqref{eq:Gk} and~\eqref{eq:k9-dt}.}
\label{tab:checks}
\end{table}

\section{Discussion}
\label{sec:conclusions}

In this paper we have computed holographic four-point correlators of $\cN=4$ SYM in which one operator is a half-BPS double particle, from light probes of single-mode LLM geometries at third order in the deformation.
In vacuum perturbation theory each of these correlators would follow from a five-point function.
Here no five-point Witten diagrams are needed: the LLM metric already contains the interactions among the fields sourced by the heavy state, and the probe obeys a linear wave equation on this metric.
The new ingredient has been the interior second-order wave.
By moving the derivatives of the first-order wave operator onto explicit kernels, we have reduced the cubic response to a finite sum of $D$-functions.
By continuing in the outgoing dimension, we have determined the coefficient of the isolated propagator at extremal vertices.

For the ellipse we have obtained two infinite families, $\langle[\cO_2^2]\,\cO_2\,\cO_p\,T_p\rangle$ and $\langle[\cO_2^2]\,\cO_2\,\cO_p\,T_{p+2}\rangle$.
For the hypotrochoid, whose background lies outside the five-dimensional gauged-supergravity truncation used for the ellipse, we have obtained the five infinite families $\langle[\cO_3^2]\,\cO_3\,\cO_p\,T_q\rangle$ with $q=p-3,\,p-1,\,p+1,\,p+3,\,p+5$, in the R-symmetry component $(\sigma,\tau)=(1,0)$.
To our knowledge none of these five has been computed explicitly before.
All results are in closed form for general $p$ (Table~\ref{tab:summary}).

These results provide a precision test of the holographic computation of correlators with a multi-particle operator.
The connected parts agree with the bootstrap result of~\cite{Aprile:2026uxe} for the ellipse and with the double-particle limit of the five-point amplitude for the hypotrochoid, and the disconnected parts agree with the double-trace term of $T_q$.
The agreement holds for all values of $p$ in Table~\ref{tab:summary} and includes the absolute normalisation, with no free constant.
It tests together the bubbling-geometry method at cubic order, the CFT results, and the projected Ward identities, which we have parametrised rather than derived.
It also confirms the hypotrochoid state at order $a^2$ and at leading order in large $N$: the absolute normalisation gives the coefficient of $[\cO_3^2]$, and the family $q=p+5$ excludes an admixture of $\cO_6$.

Our results also show which operators appear in the correlator computed by the dilaton in de Donder-Lorentz gauge.
At the fourth point this is the single-trace operator $T_q$.
In three infinite families, $q=p+2$ for the ellipse and $q=p+3$ and $q=p+5$ for the hypotrochoid, the isolated propagator gives a disconnected part, which would be absent for the single-particle operator $\cO_q$.
At the source point $x_3$, by contrast, the operator is the single-particle operator $\cO_p$.
In de Donder-Lorentz gauge the incident wave induces a further source at $x_3$ at first order, which supplies exactly the double-trace term by which $\cO_p$ differs from $T_p$, and the families $q=p-3$ and $q=p-1$ distinguish the two (Section~\ref{sec:first}).
For four single-particle operators at leading connected order, such double-trace terms affect only the free connected part of the correlator~\cite{Rastelli:2017udc}.
With a double-particle operator they can change the Mellin amplitude at order $N^{-3}$.

The non-zero connected parts contain OPE data of double- and triple-particle operators for infinite towers of KK modes.
To extract them in the family $q=p+3$, one must first subtract the disconnected part, since otherwise data of the lower correlator $\langle\cO_n\,\cO_n\,\cO_p\,\cO_{q-n}\rangle$ would be attributed to the operators exchanged in the $[\cO_n^2]\times\cO_n$ channel.

The method is not restricted to the two droplets studied here.
The bulk calculation extends directly to $n$-fold hypotrochoids with $n>3$.
Once their dual states are known through second order, this would give correlators with the double particles $[\cO_n^2]$.
As for $n=3$, the response itself could be used to test these states for an admixture of $\cO_{2n}$.
Where $\cH$ is linear in $\sigma$ and $\tau$, the remaining R-symmetry components would require a probe harmonic below maximal charge and a separate cubic-order computation.
More generally, our results show that perturbation theory around smooth supergravity solutions dual to heavy states gives direct access to the dynamics of light multi-particle states.

\section*{Acknowledgements}
We thank James Drummond, Rodolfo Russo, Kostas Skenderis and Jo\~ao Vilas Boas for useful discussions.
The work of DT was supported in part by a Royal Society Tata University Research Fellowship and by STFC Particle Physics Theory Consolidated Grant UKRI4240.
The work of AT was supported by a Royal Society Research Fellows Enhanced Research Expenses grant.
AI tools of Anthropic and OpenAI were used in the late stages of this project to bring some of the calculations to completion, to perform checks, and to draft and edit the text. The authors take full responsibility for the content. Access was granted via the Claude Team for Scientists and ChatGPT for Academic Researchers programmes.

\begin{appendix}

\section{Normalisations}
\label{app:norm}

In this appendix we collect the normalisations used in the comparisons between the supergravity and CFT results.

\subsection{Supergravity and CFT normalisations}
\label{app:twonorms}

We give supergravity results in the supergravity normalisation.
In it the response is the coefficient of $\lambda^3$, the incident wave is~\eqref{eq:phi0} with unit coefficient, the outgoing field is projected onto bulk-normalised harmonics by~\eqref{eq:project}, the boundary-leg factor $(\Delta_4-1)/(2\pi^2)$ of~\eqref{eq:GtoK} is removed, and contact integrals are written as $\hD/\pi^2$ of~\eqref{eq:Dhat}.
CFT results are given as coefficients of $N^{-3}$ in correlators of unit-normalised operators, and all comparisons between the two are made in this normalisation.
Supergravity results are converted to it by four factors of the holographic dictionary: the coefficient of the state at order $\lambda^3$, the boundary leg, the two descendant norms, and the conversion from bulk-normalised to unit-normalised harmonics.
Their product is the conversion factor $F_{k,\ell'}$, which we give in Appendix~\ref{app:conv} for both droplets.

\subsection{The conversion factor}
\label{app:conv}

The amplitudes of unit-normalised operators are $F_{k,\ell'}\,\cM^{\rm CPO}$ and, for the descendants, $F_{k,\ell'}\,\cM^{\rm desc}_{k,\ell'}$, where
\be
\label{eq:F}
F_{k,\ell'}\,=\,(q+1)(k+1)(k+2)(k+3)\,\mathcal K_{k,m}\sqrt{\frac{n^3pq}{2}}\,,\qquad
\mathcal K_{k,m}\,=\,(-1)^m\,\frac{(k-n+m+2)_m}{(k-n+1)_m}\,,
\ee
with $p=k+2$, $q=\ell'+2$ and $m=\frac12(n+q-p)$ as in~\eqref{eq:ward}.
Here $\mathcal K_{k,m}$ is the coefficient of $v^m$ in the outgoing bulk harmonic $Y^{(\ell',n-k)}$ of~\eqref{eq:harmonics}, for $k\ge n$.

The factor $F_{k,\ell'}$ is a product of four factors.
First, by~\eqref{eq:coherent} and~\eqref{eq:lineardict}, the term of order $\lambda^3$ with the one-particle bra and the two-particle ket has the coefficient $\delta_n^3/\sqrt2=N^3\lambda^3/\sqrt{2n^3}$.
After $N^3\lambda^3$ is stripped, it enters through its reciprocal $\sqrt{2n^3}$, which is $4$ for the ellipse and $3\sqrt6$ for the hypotrochoid.
Second, the outgoing light leg gives $\frac{\Delta_4-1}{2}=\frac{q+1}{2}$ in the $\hD/\pi^2$ convention.
Third, the two descendant norms give $\nu_p\nu_q$, with $\nu_p^2=p^2(p^2-1)$, since $(\tfrac14\Box)^2(x^2)^{-p}=\nu_p^2\,(x^2)^{-p-2}$.
Fourth, the light legs are converted from bulk to unit-normalised harmonics.
For an outgoing leg read off in the bulk harmonic $Y^{(\ell,\sm)}$ of~\eqref{eq:harmonics}, this conversion is
\be
\label{eq:legfactor}
\mathcal K^{(\ell,\sm)}\sqrt{\frac{2^\ell z_\ell}{\Delta-1}}\,=\,\mathcal K^{(\ell,\sm)}\sqrt{\frac{2}{(\ell+1)(\ell+2)(\ell+3)}}\,,\qquad z_\ell=\frac{2^{1-\ell}}{(\ell+1)(\ell+2)}\,,
\ee
where $\mathcal K^{(\ell,\sm)}$ is the coefficient of the highest power of $v$ in the hypergeometric polynomial of~\eqref{eq:harmonics}, the only term that survives when the harmonic is contracted with a null polarisation.
Here $z_\ell$ is the squared norm of a highest-weight harmonic of degree $\ell$ in the unit-tensor normalisation, $2^\ell z_\ell$ is that of the bulk harmonic $Y^{(\ell,\ell)}$, and $\Delta-1=\ell+3$ comes from the two-point normalisation of the bulk field.
The incoming leg, in $Y_{-k}$, enters through the reciprocal of~\eqref{eq:legfactor} with $\ell=k$ and $\mathcal K^{(k,-k)}=1$.
The two legs together give $\mathcal K_{k,m}\sqrt{p(p^2-1)/(q(q^2-1))}$.
The product of the four factors is
\be
F_{k,\ell'}\,=\,\sqrt{2n^3}\cdot\frac{q+1}{2}\cdot\nu_p\nu_q\cdot\mathcal K_{k,m}\sqrt{\frac{p(p^2-1)}{q(q^2-1)}}\,,
\ee
which is~\eqref{eq:F}.

For the ellipse family $q=p$ this gives
\be
F_{k,k}\,=\,-\frac{2\big[(k+1)(k+2)(k+3)\big]^2}{k-1}\qquad(k\ge2)\,.
\ee
For $k=1$ the factor $-2/(k-1)$ is absorbed into the endpoint rule for $\cM^{\rm desc}_{1,1}$ of Section~\ref{sec:22pp}, which gives $F_{1,1}=576$.
For $\langle[\cO_2^2]\,\cO_2\,\cO_2\,T_4\rangle$ the outgoing harmonic $Y^{(2,2)}$ has a single term, so $\mathcal K=1$ and $F_{0,2}=120\sqrt2$.

For the hypotrochoid at $k=1,2$, the pole of $\mathcal K_{k,m}$ is cancelled by the zero of the factor $L_k$ of the amplitudes in Appendix~\ref{app:mode-three-formulas}, so that $F_{k,\ell'}\,\cM^{\rm CPO}$ is continuous in $k$.
For the disconnected parts~\eqref{eq:lower33} and~\eqref{eq:k9-mellin} we find $\mathsf a_q=-k\,\Gamma(k)\,n_k\,F_{k,k+3}/(3p)$ in the family $q=p+3$ and $\mathsf a_q=k\,\Gamma(k)\,C_k\,F_{k,k+5}/(3\sqrt{p(p+2)})$ in the family $q=p+5$, and both are equal to $\sqrt2\,\sqrt{3(q-3)q}$.
Table~\ref{tab:coeffs} gives examples of $F_{k,\ell'}$.
In each case the ratio of the connected CFT amplitude to $\cM^{\rm CPO}$, after the disconnected part is subtracted in the family $q=p+3$, is constant over the Mellin plane and equals~\eqref{eq:F}.

\begin{table}[ht]
\centering\small
\renewcommand{\arraystretch}{1.3}
\begin{tabular}{@{}cll@{}}
\toprule
Primary correlator & $k$ & $F_{k,\ell'}$\\\midrule
$[3^2]\,3\,p\,(p-3)$ & $3,4,5$ & $1080\sqrt{15}$, $\;7560\sqrt3$, $\;5040\sqrt{42}$\\
$[3^2]\,3\,p\,(p-1)$ & $3,4$ & $-5400\sqrt{30}$, $\;-22680\sqrt5$\\
$[3^2]\,3\,p\,(p+1)$ & $3$ & $75600\sqrt5$\\
$[3^2]\,3\,p\,(p+3)$ & $3$ & $-226800\sqrt{15}$\\\bottomrule
\end{tabular}
\caption{Examples of the conversion factor $F_{k,\ell'}$ of~\eqref{eq:F} for the hypotrochoid.}
\label{tab:coeffs}
\end{table}

\subsection{The Mellin amplitude of the disconnected part}

Multiplying a four-point function by $g_{14}^{\,n}$ shifts only $\delta_{14}$, by $n$ units.
We use this for the disconnected part in~\eqref{eq:mixing}.
Let $\cM_{n\,n\,p\,(q-n)}$ be the coefficient of $N^{-2}$ in the Mellin amplitude of $\langle\cO_n\cO_n\cO_p\cO_{q-n}\rangle$ for unit-normalised operators.
The ratio of the Gamma-function measures gives, for the disconnected part without its coefficient $\mathsf a_q/N$,
\be
\label{eq:Mdis}
\cM^{\rm dis}_{[n^2]\,n\,p\,q}(s,t,u)\,=\,\frac{\cM_{n\,n\,p\,(q-n)}(s-n,t,u-n)}{\big(\frac{q-t}{2}\big)_n}\,,
\ee
where $(x)_n=\Gamma(x+n)/\Gamma(x)$ is the rising factorial.
The poles of $1/\big(\frac{q-t}{2}\big)_n$ in $t$ do not correspond to exchanged operators; they come from the two-point function $g_{14}^{\,n}$.
Section~\ref{sec:k7} uses this formula with $n=3$ and $q=p+3$.
Section~\ref{sec:k9} removes the factor $g_{14}^{\,3}$ in the same way from the disconnected part of the family $q=p+5$, which leaves the Mellin dependence of $\langle\cO_3\cO_3\cO_p\cO_{p+2}\rangle$.

\subsection{The Ward identity of the maximally charged ellipse correlator in Mellin space}
\label{app:Kij}

In Mellin space, with exponents $(\alpha,\beta)$ of $(U,V)$ in the descendant amplitude and $h=\alpha+\beta+5$, the WI operator acts on a CPO Mellin amplitude $\cM$ as
\be
\cW[\cM](\alpha,\beta)=\sum_{(i,j)}\cK_{ij}(\alpha,\beta)\,\cM\big(S_i,\,T_j,\,12-S_i-T_j\big)\,,\qquad S_i=2\alpha+2i+6\,,\quad T_j=2\beta+2j+4\,,
\ee
with the coefficients $\cK_{ij}$ given in Table~\ref{tab:Kij}.
\begin{table}[t]
\centering\small
\renewcommand{\arraystretch}{1.3}
\begin{tabular}{@{}cl@{}}
\toprule
$(i,j)$ & $\cK_{ij}(\alpha,\beta)$\\\midrule
$(0,2)$ & $(\alpha+1)(\alpha+2)(\beta+3)(\beta+4)/[h(h-1)]$\\
$(1,1)$ & $2\beta (\alpha+2)(\beta+2)(\beta+3)/[h(h-1)]$\\
$(1,2)$ & $-2(\alpha+2)(\beta+3)(\beta+4)/h$\\
$(2,0)$ & $\beta (\beta-1)(\beta+1)(\beta+2)/[h(h-1)]$\\
$(2,1)$ & $-2\beta (\beta+2)(\beta+3)/h$\\
$(2,2)$ & $(\beta+3)(\beta+4)$\\\bottomrule
\end{tabular}
\caption{Coefficients of the WI operator of~\eqref{eq:maxWI} in Mellin space, for the maximally charged ellipse correlator.}
\label{tab:Kij}
\end{table}

\subsection{Explicit mode-three formulas}
\label{app:mode-three-formulas}

In the supergravity normalisation of $\cM^{\rm CPO}$, which~\eqref{eq:F} converts to unit-normalised operators, the connected amplitudes of the five families, for $p\ge5$, are
\be
\begin{aligned}
\cM^{\rm CPO,con}_{[3^2]\,3\,p\,(p-3)}&=-\frac{L_k}{3k(k+1)(k+2)(k+3)}\\&\qquad\times\frac{(t-k-5)^2(t-k-7)\,\Pi_1(s,t-k)}{(s-5)(s-7)(u-k)(u-k-4)(u-k-6)}\,,\\
\cM^{\rm CPO,con}_{[3^2]\,3\,p\,(p-1)}&=-\frac{8L_k}{3k(k+1)(k+2)^2(k+3)}\\&\qquad\times\frac{(t-k-5)(t-k-7)\,\Pi_3(k;\bar s,\bar u)}{(s-5)(s-7)(u-k)(u-k-2)(u-k-4)(u-k-6)}\,,\\
\cM^{\rm CPO,con}_{[3^2]\,3\,p\,(p+1)}&=-\frac{16L_k}{3(k+1)^2(k+2)^2(k+3)(k+4)}\\&\qquad\times\frac{(t-k-5)\,\Pi_5(k;\bar s,\bar u)}{(s-5)(s-7)(u-k-2)(u-k-4)(u-k-6)}\,,\\
\cM^{\rm CPO,con}_{[3^2]\,3\,p\,(p+3)}&=\frac{4L_k}{3(k+1)(k+2)^2(k+3)^2(k+4)(k+6)}\\&\qquad\times\frac{(t-k-5)\,\Pi_7(k;\bar s,\bar u)}{(s-5)(s-7)(u-k-4)(u-k-6)}\,,\\
\cM^{\rm CPO,con}_{[3^2]\,3\,p\,(p+5)}&=0\,,
\end{aligned}
\ee
with $s+t+u=9+p+q$, $p=k+2$, $L_k=(k-1)(k-2)/\Gamma(k)$, $\bar s=(5-s)/2$ and $\bar u=(u-k-4)/2$.
The polynomials are $\Pi_1(s,\bar t)=\bar t^{\,2}+s\bar t-5\bar t-7s+34$, with $\bar t=t-k$, and
\be
\begin{aligned}
\Pi_3(k;\bar s,\bar u)={}&6(3-\bar s+\bar u)\big[4\bar s-2\bar u+\bar s\bar u+(1-\bar s)\bar u^2+\bar u^3\big]\\
&+k\big[4(\bar s-3)(\bar s-2)+(12-29\bar s+9\bar s^2)\bar u-\bar s(1+\bar s)\bar u^2+2\bar s\bar u^3\big]\\
&+k^2 \bar s(1+\bar u)\big[8-4\bar s+(1+\bar s)\bar u\big]\,,\\[2pt]
\Pi_5(k;\bar s,\bar u)={}&-(1+\bar u)\big[2(\bar s-3)(\bar s-2)(\bar s+2)+(-3+14\bar s-6\bar s^2)\bar u\\
&\hspace{28mm}+(-12+7\bar s)\bar u^2-3\bar u^3\big]\\
&+k\big[-3(2+6\bar s-5\bar s^2+\bar s^3)+(-6-7\bar s+4\bar s^2)\bar u\\
&\hspace{28mm}+\bar s(7-2\bar s)\bar u^2+2\bar s\bar u^3\big]\\
&+k^2 \bar s\big[(\bar s-1)(2\bar s-7)+(1+\bar s)\bar u(\bar u+2-\bar s)\big]\,,\\[2pt]
\Pi_7(k;\bar s,\bar u)={}&2\bar u\big[6+\bar s+(5-\bar s)\bar u+\bar u^2\big]\\
&+k\bar s\big[-(k+1)(\bar s-3)(\bar s-2)+\big(13-\bar s+k(1+\bar s)\big)\bar u+2\bar u^2\big]\,.
\end{aligned}
\ee
In the family $q=p+3$ the connected amplitude has no pole at $t=k+9$, unlike the response, whose disconnected part contains it (Section~\ref{sec:k7}).

\section{The exchange integral at an extremal vertex}
\label{app:extremal}

In this appendix we evaluate the exchange integrals of Section~\ref{sec:ext} at finite $\eta$ and derive~\eqref{eq:fullboundary}.

At finite $\eta$ the exchange integral converges, but the finite sum~\eqref{eq:DFR} still does not apply, since $n+(\Delta_4-\eta)+2j-\Delta_I=2n+2j-\eta$ is not an even integer.
The integral is instead given exactly by the integral representation of D'Hoker and Freedman~\cite[eq.~(3.11)]{DHoker:1998ecp}.
By conformal covariance we may place $x_l$ at infinity and $x_4$ at the origin.
Removing the overall factor $|x_l|^{-2n}$, which is common to the three structures, gives $P_j(Z;0)=z^{\,n+j}K_{\Delta_4-\eta+j}(Z;0)$, and we write $K_\Delta(W;\infty)\equiv w_0^{\,\Delta}$.
The two kernels in $P_j$ now have weights $n+j$ and $\Delta_4-\eta+j$, and we use the invariant $\chi\equiv\chi_{l4}(W)$ of Section~\ref{sec:adjoint}, which in this frame is $\chi=w_0^2/|W|^2$.
In our normalisation of the Green function~\eqref{eq:green}, Eq.~(3.11) of~\cite{DHoker:1998ecp} with $d=4$ reads
\be
\label{eq:DF311}
\begin{aligned}
&\int\dd\mu(Z)\,G_{\Delta_I}(W,Z)\,P_j(Z;0)\\
&\qquad=\,\frac{\Delta_I-1}{4}\,\frac{\Gamma(\hat a_j)\,\Gamma(\hat b)}{\Gamma(\Delta_4-\eta+j)\,\Gamma(\Delta_I)}\;\chi^{n+j}\,K_{\Delta_I-\eta}(W;0)\\
&\qquad\quad\times\int_0^1\dd\gamma\;\gamma^{\frac\eta2-1}\,(1-\gamma)^{\Delta_4-\eta+j-1}\,\big[\gamma+(1-\gamma)\chi\big]^{-n-j}\;{}_2F_1(\hat a_j,\hat b;\hat c;\gamma)\,,
\end{aligned}
\ee
with
\be
\hat a_j\,=\,\Delta_4-2+j-\tfrac\eta2\,,\qquad\hat b\,=\,\Delta_I-\tfrac\eta2\,,\qquad\hat c\,=\,\Delta_I-1\,.
\ee
The power $\gamma^{\eta/2-1}$ is $\gamma^{\Delta_I-\hat b-1}$ of~\cite{DHoker:1998ecp}, and its exponent is the same for all $j$.
At $\eta=0$ it gives the logarithmic divergence described in Section~\ref{sec:ext}, and at finite $\eta$ the integral converges.

The isolated propagator is the leading term of~\eqref{eq:DF311} at small $\chi$.
For $\chi\to0$ the $\gamma$-integral is dominated by $\gamma\sim\chi$, where the factor $(1-\gamma)^{\Delta_4-\eta+j-1}\,{}_2F_1$ may be set to one.
Substituting $\gamma=\chi\hat\sigma$ and extending the $\hat\sigma$-integral to infinity gives the exact coefficient of the leading power,
\be
\label{eq:leading}
\begin{aligned}
&\chi^{n+j}\int_0^1\dd\gamma\;\gamma^{\frac\eta2-1}\,(1-\gamma)^{\Delta_4-\eta+j-1}\,\big[\gamma+(1-\gamma)\chi\big]^{-n-j}\,{}_2F_1(\hat a_j,\hat b;\hat c;\gamma)\\
&\qquad\,=\,\frac{\Gamma\big(\frac\eta2\big)\,\Gamma\big(n+j-\frac\eta2\big)}{\Gamma(n+j)}\;\chi^{\eta/2}\,\big[1+O(\chi)\big]+O\big(\chi^{n+j}\big)\,.
\end{aligned}
\ee
Since $K_{\Delta_I-\eta}(W;0)\,\chi^{\eta/2}=K_{\eta/2}(W;\infty)\,K_{\Delta_I-\eta/2}(W;0)$, this term is the isolated propagator~\eqref{eq:isolated} continued to finite $\eta$, and it is the same function for all three structures.

It is convenient to write the coefficient of the isolated propagator in the $j$-th exchange integral as $E(\eta)\,R_j(\eta)$, where the common factor $E(\eta)$ contains the pole and the $R_j(\eta)$ are finite.
From~\eqref{eq:DF311} and~\eqref{eq:leading} we read off
\be
\label{eq:Eeta}
E(\eta)\,=\,\frac{\Delta_I-1}{4}\,\frac{\Gamma\big(\frac\eta2\big)\,\Gamma\big(\Delta_I-\frac\eta2\big)}{\Gamma(\Delta_I)}\,=\,\frac{\Delta_I-1}{2}\,\Big[\frac1\eta+O(1)\Big]
\ee
and
\be
\label{eq:Rj}
R_j(\eta)\,=\,\frac{\Gamma\big(n+j-\frac\eta2\big)\,\Gamma\big(\Delta_4-2+j-\frac\eta2\big)}{\Gamma(n+j)\,\Gamma(\Delta_4+j-\eta)}\,.
\ee
Summing over the three structures with their couplings, the coefficient of the isolated propagator is $E(\eta)\,S(\eta)$, with
\be
\label{eq:Seta}
S(\eta)\equiv\sum_{j=0}^2c_j(\eta)\,R_j(\eta)\,=\,\eta\,(2\Delta_I-4-\eta)\,\frac{\Gamma\big(n+1-\frac\eta2\big)\,\Gamma\big(\Delta_4-1-\frac\eta2\big)}{\Gamma(n+1)\,\Gamma(\Delta_4-\eta)}\,,
\ee
where $c_j(\eta)$ are the couplings~\eqref{eq:cj} at the continued dimension.
Since $S(0)=0$, the common $1/\eta$ pole of $E(\eta)$ cancels.
The finite part of $E(\eta)$ then drops out as well, and the limit is a ratio of the form `$\eta/\eta$',
\be
\lim_{\eta\to0}E(\eta)\,S(\eta)\,=\,\frac{\Delta_I-1}{2}\,S'(0)\,,\qquad S'(0)\,=\,\frac{2(\Delta_I-2)}{\Delta_4-1}\,.
\ee

The remaining terms of~\eqref{eq:DF311}, of higher order in $\chi$, have finite limits as $\eta\to0$.
Summing them over the three structures with their couplings and adding the isolated propagator, we obtain~\eqref{eq:fullboundary}.

The result~\eqref{eq:Seta} can also be checked algebraically.
The operator $-\nabla_A^2+\Delta_I(\Delta_I-4)$ maps $P_j$ into a combination of $P_j$ and $P_{j+1}$.
Eliminating $P_1$ and $P_2$ leaves $\frac{S(\eta)}{R_0(\eta)}\,P_0$, whose exchange integral contains the isolated propagator with coefficient $E(\eta)S(\eta)$, and the same elimination gives the local terms in~\eqref{eq:fullboundary}.

\section{Low levels}
\label{app:low}

In this appendix we describe the limit in $k$ that gives the first-order wave and the correlators at the low levels.

For $1\le k<n$ the first-order wave is a limit of the solutions~\eqref{eq:phi1n2} and~\eqref{eq:phi1n3}, taken as follows.
The harmonics, together with the factors $k-1$, $k-2$, \dots\ that multiply them in the solution, are first rewritten in a form that is regular at the low levels, for example
\be
(k-1)\,Y^{(k,2-k)}=\big[k-1-(k+1)\sin^2\theta\big]\,e^{i(2-k)\phi}\sin^{k-2}\theta\,,
\ee
and its shifts in $k$, and only then is $k$ set to its value.
The right-hand side is a polynomial in $\sin^2\theta$ times a power of $\sin\theta$, so it continues to any $k$, and at the endpoints it becomes a regular harmonic,
\be
\label{eq:Ylims}
\lim_{k\to1}(k-1)\,Y^{(k,2-k)}=-2\,Y_1\,,\qquad \lim_{k\to2}(k-2)\,Y^{(k-1,3-k)}=-2\,Y_1\,.
\ee
Written in this form the source is analytic in $k$, which justifies the limit.
For $k=1$ this gives, for both droplets,
\be
\Phi^{(1)\prime}_{k=1}=\frac{2(n-1)}{n}\,s_{n-1}\,\widehat B_4\,Y_{n-1}\,.
\ee
For the hypotrochoid at $k=2$ both terms of~\eqref{eq:phi1n3} survive.
The second has the vanishing factor $k-2$, which multiplies the pole of $Y^{(k-1,3-k)}$, and~\eqref{eq:Ylims} gives
\be
\label{eq:phi1k2}
\Phi^{(1)\prime}_{k=2}\big|_{n=3}=-\frac{16}{15}\,s_2\,\widehat B_5\,Y^{(2,0)}\,Y_1+\frac25\,s_1\,\widehat B_4\,Y_1\,.
\ee
Here $Y^{(2,0)}Y_1$ is not an eigenfunction of $\Box_S$.
The sphere Laplacian of $Y^{(k,2-k)}\,Y_1$ contains the term $4(k-2)\,Y^{(k-1,3-k)}$, which tends to $-8Y_1$ as $k\to2$ and is cancelled by the second term of~\eqref{eq:phi1k2}.
For $k=0$ the source vanishes, so $\Phi^{(1)\prime}_{k=0}=0$.
The same limit in $k$ also gives the cubic correlators at the low levels directly from the general-$k$ amplitudes (Sections~\ref{sec:22pp} and~\ref{sec:five}).
For the ellipse we have also computed them separately, and the two agree.

For the hypotrochoid at $k=0,1,2$ ($p=2,3,4$) we use this limit; at $k=1,2$ we have also computed the correlators separately, and the two agree.
The incident wave, the first-order wave and the background operators continue to the low levels as described above.
The outgoing harmonic $Y^{(\ell',\,3-k)}$ has a pole in this limit.
One multiplies it by the factor that cancels the pole, takes $k\to1$ or $k\to2$, and identifies the result with the regular harmonic, as in~\eqref{eq:Ylims}.
The zero mode $k=0$ works the same way.
A harmonic of degree $k-3+2m$ and charge $3-k$ exists only if $k-3+2m\ge|3-k|$.
Thus $p=2$ has the families $q=p+3$ and $q=p+5$, $p=3$ has $q=p+1$, $p+3$ and $p+5$, and $p=4$ has $q=p-1$, $p+1$, $p+3$ and $p+5$.
In these nine cases, and only in these, the zero of the factor $L_k=(k-1)(k-2)/\Gamma(k)$ of the amplitudes in Appendix~\ref{app:mode-three-formulas} is cancelled by the pole of the outgoing bulk harmonic.
At $p=3,4$, and for $q=p+1$ at $p=2$, the factor $L_k$ also removes the absent families.
At $p=2$ the absent families $q=p-3$ and $q=p-1$ would have $q=-1$ and $q=1$ and are excluded directly.
The connected amplitudes in all nine cases agree with the double-particle limit of the five-point amplitude, as rational functions of both Mellin variables, and in the family $q=p+5$ the connected part vanishes on both sides.
At $p=2,3,4$ the coefficient of the disconnected part also has the predicted value, $\mathsf a_q=\sqrt2\,\sqrt{3(q-3)q}$, in both families $q=p+3$ and $q=p+5$.

\end{appendix}

\newpage
\begin{adjustwidth}{-3mm}{-3mm}
\bibliographystyle{utphys}
\bibliography{microstates,extra}
\end{adjustwidth}

\end{document}